\documentclass[ %
 reprint,
superscriptaddress,
nofootinbib,
nobibnotes,
amsmath,amssymb,
aps,
prd, 
floatfix,
hidelinks,
]{revtex4-2}

\usepackage{graphicx}
\usepackage{dcolumn}
\usepackage{bm}
\usepackage[mathlines]{lineno}
\usepackage{xcolor, soul} 
\usepackage{xurl}

\usepackage{academicons}
\usepackage{pifont}
\usepackage{orcidlink}
\usepackage{tabularx}
\usepackage{adjustbox}
\usepackage{multirow}
\usepackage{caption}
\usepackage{subcaption}
\usepackage{enumitem}
\usepackage{physics}
\usepackage{color}

\newcommand{\lisax}{\texttt{lisax}}

\definecolor{cyan}{rgb}{0,0.6,0.6}
\definecolor{lightbrown}{rgb}{0.6,0.6,0}
\definecolor{orange}{rgb}{0.9,0.5,0}
\definecolor{magenta}{rgb}{1,0,1}
\definecolor{purple}{rgb}{0.8,0.4,0.8}

\newcommand{\sissa}{SISSA, Via Bonomea 265, 34136 Trieste, Italy \&  INFN Sezione di Trieste}

\newcommand{\ifpu}{IFPU - Institute for Fundamental Physics of the Universe, Via Beirut 2, 34014 Trieste, Italy}

\begin{document}


\title{Prospects on identifying quasi-normal modes with LISA}

\author{Chantal Pitte \orcidlink{https://orcid.org/0009-0009-0524-7292}}
    \email{cpitte@sissa.it}
\affiliation{\sissa}
\affiliation{\ifpu}

\date{\today}

\begin{abstract}

In this study we present the applicability of different methods to identify and rank the quasi-normal modes (QNMs) in the ringdown of a massive black hole binary observed by LISA. The comparison of three methods involves a Gram-matrix partial-SNR criterion, a notch-filter residual, and an $\mathcal{F}$-statistic. We test them on an analytic QNM model with known mode content and on a numerical-relativity (CCE) waveform. The notch filter redistributes power between neighbouring modes, so it can favour subdominant modes. Starting from the resulting ranking, we infer the remnant mass and spin together with the amplitude and phase of each mode. We use two approaches: fixed-mode inference, which adds modes one at a time and compares evidences, and a reversible-jump sampler over mode sets. The two approaches select consistent mode content, and the same few modes have only weak support in both. This mode content agrees with the fast $\mathcal{F}$-statistic ranking, which can therefore guide the Bayesian analysis at a small fraction of its cost. For a source with $q=4$, $\chi_{1,2}=0.4$ and $M = 1.5\times10^{6}\,M_\odot$ at 10 Gpc, we identify $9$ QNMs in the CCE waveform (ringdown SNR of $407$ from $20\,M$ after the peak), including three overtones and a quadratic mode, and $10$--$11$ in the analytic model (SNR $424$), where the quadratic $(220\times220)$ is boosted by the noise realisation.

\end{abstract}


\maketitle

\section{Introduction}\label{sec:intro}

After the coalescence of two black holes, the resulting object slowly relaxes towards its stationary phase through the emission of gravitational waves (GW) in a regime known as the ringdown. 

Future gravitational wave detectors, such as the Einstein Telescope (ET), Cosmic Explorer (CE) and the Laser Interferometer Space Antenna (LISA), have the potential to observe ringdown signals with high signal-to-noise ratio (SNR)~\cite{Yi:2024elj}. The increase in SNR goes hand in hand with the increase in the detectability of different modes in the waveform. This subject has been of great interest in the community since the detection of the fundamental mode $(\ell, m, n) = (220)$, as the first observed quasi-normal mode (QNM)~\cite{LIGOScientific:2016lio, Isi:2019aib}. Subsequent events have been analysed in search of higher modes in the ringdown, resulting in several of them having small to substantial evidence of the presence of higher modes, e.g. $(\ell, m, n) = (330), (221), (210), (200)$ on top of the dominant one \citep{LIGOScientific:2019fpa, LIGOScientific:2020tif, LIGOScientific:2021sio, LIGOScientific:2026wpt, LIGOScientific:2026oim, Ghosh:2021mrv, Wang:2025baj, Capano:2021etf, Siegel:2023lxl, Siegel:2025xgb, Wang:2025rvn}.  

The interest in detecting more modes is, primarily, to correctly estimate the remnant black hole (BH) parameters, and secondly, to put General Relativity (GR) to the test. The QNM frequencies are determined solely by the underlying metric, thus for a Kerr BH, they are determined by the remnant's mass and spin~\cite{1973ApJ_T, 1973ApJ_P}. In conclusion, any deviation from the expected values will be a clear signature of physics beyond GR. Note, however, that for this kind of test a minimum of two modes is required. 

There has been an increasing interest in the ringdown description. Even though great developments have been made in the last decade from the theory side as well as from the data analysis side (see \cite{Berti:2025hly} for the latest review), resolving multiple modes remains a challenge, not only because the early-time of the ringdown, known as the prompt response, is dominated by nonlinearities that we cannot fully characterise, or because the late-time waveform, known as the tail, is overtaken by the noise, but because the sum of several modes is hard to disentangle. Current and future detectors are more sensitive to frequency measurements than time signatures. This translates into having a better resolution for the real part of the complex frequency than for the imaginary part. Moreover, even with a precise frequency measurement, weaker modes can be buried under the Lorentzian profile of the dominant mode, which complicates their resolution. Moreover, overtones live shorter than fundamental tones pushing the analysis towards early-times, where the nonlinearities take place. These two overlapping regimes coexist, raising the question of overfitting vs real detection, conditioned on the starting time of the analysis, see e.g. \citep{Isi:2019aib, Giesler:2019uxc, Carullo:2023gtf, Isi:2023nif, Cotesta:2022pci} for an interesting discussion.

One exciting problem nowadays, from the data analysis side, is to find a way to correctly characterise the different modes present in the ringdown, while estimating the parameters of the final object. Most studies use the standard Bayes factor to compare different models by adding and/or subtracting one mode at a time~\cite{Carullo:2018sfu, Isi:2019aib, Cotesta:2022pci, Finch:2022ynt, Capano:2021etf, Siegel:2023lxl, Gennari:2023gmx, Siegel:2025xgb, Wang:2025rvn}. The outcome of this approach also depends on the choice of starting time. Alternative techniques to disentangle the modes have recently been investigated, for example the empirical and variational mode decomposition (EMD, VMD) methods of \cite{Krolak:2026ick}, the QNM filter method~\cite{Ma:2022wpv}, or machine learning methods such as \cite{Bhagwat:2021kfa, Lee:2021isa, Crisostomi:2023tle}. Nevertheless, the issue is still an open question for rich QNM ringdown datasets, such as the ones we expect to see with third-generation detectors.

With the goal of preparing for LISA signals, we compare different methods in the detection and inference of ringdown signals. The paper is organised as follows. We start with the ringdown waveform definition in Sec.~\ref{sec:waveform}. Sec.~\ref{sec:methodology} presents the methodology, which includes the general Bayesian framework description. In Sec.~\ref{sec:mode_selection_intro}, we describe different pre-processing methods to identify and rank the potential modes, while Sec.~\ref{sec:inference_intro} establishes the parameter inference methods. In Sec.~\ref{sec:results} we show, compare and comment on the results from both sections. Finally, we conclude in Sec.~\ref{sec:conclusion}.

\section{Ringdown waveform}\label{sec:waveform}

For the generation of the ringdown waveforms we use \texttt{Lisaring}, which is a package used in previous 
analyses~\cite{Pitte:2024zbi, Pitte:2024yhl}, but updated with \texttt{jax}~\cite{jax2018github}. 

The ringdown is modelled as an infinite sum of damped sinusoids modulated by the spin-weighted spheroidal harmonics, where each mode is labelled by its polar and azimuthal numbers $(\ell, m)$ and its overtone number $n$

\begin{align}\label{eq:spheroidal}
    h_{+}(t) - i h_{\times}(t) =  \sum_{lmn} h_{lmn}(t){}_{-2}S_{lmn}(a_f\Tilde{\omega}_{lmn}; \theta, \varphi).
\end{align}
The spheroidal harmonics (${}_{-2}S_{l'mn}(a_f \Tilde{\omega}_{lmn}; \theta, \varphi)$) are related to the spherical ones (${}_{-2}Y_{l'm}(\theta, \varphi)$) through

\begin{align}\label{eq:spheroidal-spherical}
    {}_{-2}S_{lmn}(a_f\Tilde{\omega}_{lmn}; \theta, \varphi) = \sum_{l'} \mu_{l'lm}(a_f\Tilde{\omega}_{lmn}) {}_{-2}Y_{l'm}(\theta, \varphi),
\end{align}
with $\mu_{l'lm}(a_f\Tilde{\omega}_{lmn})$ the spherical-spheroidal mixing coefficients. The angles $(\theta, \varphi)$ are the inclination and phase of the remnant. Each sinusoid is

\begin{equation}\label{eq:h_spheroidal}
    h_{lmn}(t) =  A_{lmn} e^{i(\phi_{lmn} - \Tilde{\omega}_{lmn}t)}.
\end{equation}
The  real part of the complex frequency $\Tilde{\omega}_{lmn}$ defines the oscillation frequency $\omega_{lmn}$ and the inverse of the imaginary part, the damping time $\tau_{lmn}$
\begin{equation}
    \Tilde{\omega}_{lmn} = \omega_{lmn} + i/\tau_{lmn}.
\end{equation}

The amplitude and phase associated with each mode $(A_{lmn}, \phi_{lmn})$ are related to its excitation in the pre-merger phase, thus depending on the parameters of the initial black holes \cite{Kamaretsos:2011um, Kamaretsos:2012bs}. In our setup, we use the fits from \texttt{jaxquelin}~\cite{Cheung:2023vki} to describe the amplitudes. \texttt{Lisaring}, nevertheless, allows for the use of \texttt{qnmfits}~\cite{MaganaZertuche:2021syq}, \texttt{postmerger}~\cite{Pacilio:2024tdl} and London et al.~\cite{London_2020} \footnote{The modes that these packages are fitted to do not always overlap. See~\cite{Berti:2025hly} for their comparison.}. The spherical-spheroidal mixing coefficients used are from the tables in \cite{Berti:2014fga}, while the QNM values are computed with \texttt{qnm}~\cite{Stein:2019mop}. 

For the response of LISA we use \lisax{}~\cite{lisax_prep}, where only the sky localisation in equatorial coordinates --right ascension and declination $\{\alpha, \delta\}$-- is required, together with the polarised strain in a given time array $\{h_+(t), h_{\cross}(t)\}$.

\section{Methodology}\label{sec:methodology}

For the first part of the analysis, we produce a noisy dataset for the full inspiral-merger-ringdown (IMR) estimate. We generate a random Gaussian noise drawn from the SciRD power spectral density (PSD)~\cite{SciRD}, and inject a waveform using \texttt{phentax}~\cite{Santini:2026yyq}, the \texttt{jax} version of IMRPhenomTHM~\cite{Estelles:2020twz}, with the parameters in Table~\ref{tab:params_inj} passed through the response (\lisax{}). The parameters are given in the detector frame, where the subindex $i$ in the mass and the dimensionless spin ($m_i, \chi_i$) indicates the primary and secondary black hole, $D_L$ is the luminosity distance, $\iota$ the inclination, $\phi$ the phase evolved to $4$ h before the merger, $\psi$ the polarisation, and $\alpha, \delta$ the equatorial longitude and latitude. Afterwards, we infer the parameters with the same IMR waveform. The goal of this first step is to obtain a robust parameter estimation (PE), with uncertainties, to inform the subsequent analysis. Hence, we do not use a numerical relativity (NR) waveform as injection here, since for such a high SNR ($\sim 2500$), we can get biased parameters due to mismodelling. By the time LISA flies we expect these issues to be resolved. The results are labelled as IMR estimation in the same table. The time of coalescence is not written here since its error is below $1$ s for this system and would not affect the analysis. However, because the ringdown starting time is not well defined, several starting times in the vicinity of the luminosity peak should be considered~\cite{Isi:2019aib, Giesler:2019uxc, Carullo:2023gtf}. Here, we set the starting time at $t_0=20\, M_f$, in agreement with other studies. Along the same lines, we fix the sky localisation to the true value. Thus, no error from these parameters is introduced in the waveform. We leave the study of their impact for future analyses. 

    \begin{table}[t]
    \centering
\begin{ruledtabular}
    \begin{tabular}{c c}    
        Spherical $(\ell , m)$ & QNMs  $(\ell , m, n)$\\
        \hline
        $(2,\pm 2)$ & $(220)$, $(221)$, $(2-20)$\\
        $(2,\pm 1)$ &  $(210)$, $(211)$, $(2-10)$\\
        $(3,\pm 3)$, $(3,\pm 2)$ & $(330)$, $(331)$, $(320)$\\
        $(4,\pm 4)$ & $(440)$, $(220\!\times\!220)$\\
        $(5,\pm 5)$ &  $(550)$, $(220\!\times\!330)$\\  
    \end{tabular}
\end{ruledtabular}
    \caption{Spherical harmonics kept from the CCE waveform and the QNMs of the analytic model $\mathcal{M}_{13}$ that contribute to each of them.}
    \label{tab:all_modes}
\end{table}

For the second part of the analysis, instead of using the IMR waveform with only 4 modes \{$(2,2), (3,3), (4,4), (2,1)$\}, we use two different signals to be analysed. The first one, an analytic model, is a ringdown-only signal corresponding to the parameters in Table~\ref{tab:params_inj} with the model $\mathcal{M}_{13}$ containing $13$ QNMs, provided by \texttt{jaxquelin} amplitude and phase fits. The second one is a NR-CCE waveform, meaning that we use a numerical relativity solution with the Cauchy-characteristic extraction (CCE) method and translated to the super-rest frame ~\cite{MaganaZertuche:2021syq, Mitman:2021xkq, Scheel:2025jct}, labelled from now on ``CCE''. We want to test our ability to identify different modes on these two signals sharing the same generator parameters. The analytic model works as a benchmark to test the sampler's performance, while the CCE is the expected signal. To avoid biases from unmodelled amplitudes in the NR waveform, we use only the spherical modes listed in Table~\ref{tab:all_modes}.
The analysis dataset contains $N = 16384$ samples at $\Delta t = 1$\,s, starting at $t_{\rm start} = 20\,M_f^{\rm IMR}$ ($\sim 142$\,s), where $M_f^{\rm IMR}$ is the external IMR estimate. The window covers about $192$ cycles of the $(220)$ mode. The resulting ringdown SNR is $424$ ($407$) for the analytic model (CCE) dataset. Moreover, the injected noise is a single realisation (seed 4242), identical for all methods, i.e. the mode selection described in Sec.~\ref{sec:mode_selection_intro} and both PE methods described in Sec.~\ref{sec:inference_intro}.

\begin{table}
    \centering
    \renewcommand{\arraystretch}{1.3}
\begin{ruledtabular}
    \begin{tabular}{c c c }
        Parameter & True value & IMR estimation\\ 
        \hline
        $m_1$ [$10^6\,M_\odot$] & 1.2 &  $1.1999^{+0.0012}_{-0.0042}$ \\
        $m_2$ [$10^5\,M_\odot$] & 3.0 & $3.0007^{+0.0084}_{-0.0026}$  \\
        $\chi_1$ & 0.4 & $0.397^{+0.004}_{-0.006}$  \\
        $\chi_2$ & 0.4 & $0.423^{+0.030}_{-0.026}$ \\
        $D_L$ [Mpc] & 10000 & $9980^{+120}_{-146}$\\
        $\iota$ [rad] & 1.0472 & $1.0477^{+0.0082}_{-0.0069}$  \\
        $\phi$ [rad] (-4h) & 0.0 $\rightarrow$ 0.5997 & $0.6020^{+0.0043}_{-0.0044}$ \\
        $\psi$ [rad] & 1.0472  & $1.0458^{+0.0040}_{-0.0041}$\\
        $\alpha$ [rad] & 3.52023459 & $3.5209^{+0.0019}_{-0.0019}$\\
        $\delta$ [rad] & 0.70592597 & $0.7057^{+0.0019}_{-0.0016}$ \\
    \end{tabular}
\end{ruledtabular}
    \caption{Injected parameters and inferred IMR values.}
    \label{tab:params_inj}
\end{table}

\subsection{Time domain analysis}\label{sec:time_domain}

In a Bayesian approach, the posterior distribution of the signal parameters $\boldsymbol{\theta}$ given the observed data $d$ is 
\begin{equation}\label{eq:posterior}
    p(\boldsymbol{\theta} \vert d, \mathcal{M}) = \frac{p(d\vert \boldsymbol{\theta}, \mathcal{M}) \,  p(\boldsymbol{\theta} \vert \mathcal{M})}{p(d \vert \mathcal{M})},
\end{equation}
where $p()$ are the probability density functions, $\boldsymbol{\theta}$ is the vector of the physical parameters, and $\mathcal{M}$ determines the assumed model. The likelihood, prior, and evidence are respectively defined as 
\begin{align}\label{eq:evidence}
    \mathcal{L}(\theta) & =  p(d\vert \boldsymbol{\theta}, \mathcal{M}) \nonumber \\
    \pi(\theta) & = p(\boldsymbol{\theta} \vert \mathcal{M})\\
    \mathcal{Z} & = p(d \vert \mathcal{M}) =  \int_{\Theta} \mathcal{L} (\theta) \pi (\theta) d\theta \nonumber
\end{align}
    
For a stationary noise with covariance matrix $\mathbf{C}$, the likelihood takes the form
\begin{equation}\label{eq:log}
    \mathcal{L} =  \frac{1}{\sqrt{\text{det}(2\pi \mathbf{C})}}e^{-\frac{1}{2}(d -h(\boldsymbol{\theta}))\mathbf{C}^{-1}(d -h(\boldsymbol{\theta}))},
\end{equation}
whose logarithm can be written, up to a constant, as
\begin{equation}\label{eq:log_expand}
    \ln \mathcal{L} = -\frac{1}{2}\langle d - h(\boldsymbol{\theta})\vert d -h(\boldsymbol{\theta})\rangle,
\end{equation}
which can be decomposed as 
\begin{equation}
\label{eq:lkh}
    \ln \mathcal{L} = \langle d \vert h(\boldsymbol{\theta})\rangle  - \frac{1}{2} \langle h(\boldsymbol{\theta}) \vert h(\boldsymbol{\theta}) \rangle -\frac{1}{2} \langle d \vert d\rangle.
\end{equation}
Note that we used the definition of the inner product in the time domain defined as 
\begin{equation}\label{eq:inner_prod}
    \langle a \vert b\rangle = \sum_{i,j=0}^{N-1} a_i(\boldsymbol{\theta})^T\mathbf{C}^{-1}_{ij} b_j(\boldsymbol{\theta}),
\end{equation}
where $N$ is the number of time samples, so that $T = N\Delta t$ is the total duration.

\begin{figure*}[ht!]
    \centering
    \includegraphics[width=0.9\linewidth]{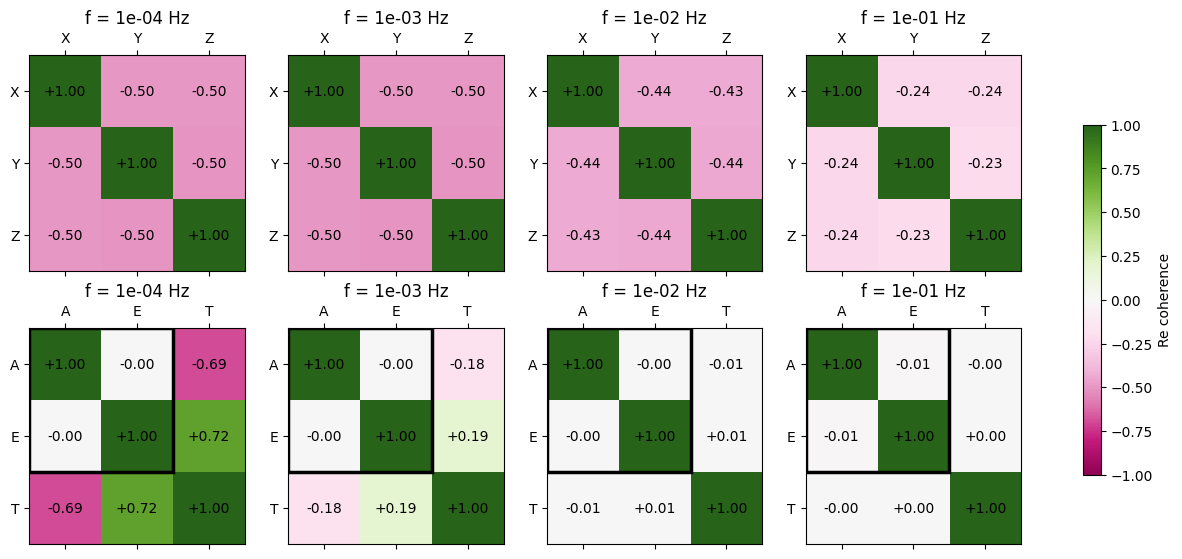}
    \caption{Correlation of the noise at a given frequency. Top: Coherence between channels X, Y and Z. Bottom: Coherence between channels A, E and T.}
    \label{fig:coherence}
\end{figure*}

For this analysis we use channels $A$ and $E$ which are uncorrelated. We show in Fig.~\ref{fig:coherence} that this assumption is perfectly safe when ignoring channel $T$, which has some coherence with the other channels at low frequency. Therefore, we can compute the likelihood as the sum of two independent channels
\begin{equation}
\label{eq:lkh_tdi}
    \ln \mathcal{L} = \sum_{I=A,E} \ln \mathcal{L}_{I}.
\end{equation}

To obtain the covariance matrix, we use the same method as in~\cite{Pitte:2024zbi} with an analytical power spectral density (PSD), namely the analytic SciRD PSD. The auto-covariance function (ACF) is computed following~\cite{Isi:2021iql}, and the Toeplitz matrix is inverted as described in, e.g.,~\cite{Pitte:2024yhl}. The advantage of using uncorrelated channels is that the inversion of the matrix is done one channel at a time ($1 \times 1 \times nt$), with $nt$ the number of time points, which accelerates the likelihood computation, instead of the more expensive full ($3 \times 3 \times nt$) matrix.

\subsection{Mode selection}\label{sec:mode_selection_intro}

As the number of modes increases, both complexity and convergence time increase. Therefore, before running the samplers, we identify the modes likely present in the waveform. The fixed-mode analysis relies on this ranking, while for the reversible-jump sampler it serves as an estimate of the needed modes and a guide for the amplitude proposals.

There are several ways to select the QNMs. Most analyses rank individual modes by their SNR, which is only valid if one assumes modes to be orthogonal. Although this has received little attention (see however~\cite{London:2020uva, London:2022urb}), the spheroidal harmonics evaluated at the QNM frequencies are not orthogonal to each other, but only bi-orthogonal with respect to the so-called adjoint-spheroidal harmonics~\cite{London:2020uva}. 
Then, the possible correlation between modes needs to be accounted for. In the case of LISA, this effect is even more relevant due to the mixing of frequencies in the response, see for example \cite{Pitte:2023ltw}, where this effect is visible for the spherical harmonics in a full IMR analysis. 

With this in mind, we search for other ways to set a robust method to rank the modes. One particular challenge is that the SNR, and thus, the amplitude of each mode is linked to the progenitor's parameters. This means that one could sample from the IMR posteriors and study the SNR of all possible modes with the aforementioned amplitude fits. However, to reduce computational cost, either the posterior mean parameter values or the maximum-likelihood estimates could be used. We use the \textit{maximum a posteriori} (MAP), which corresponds to the maximum-value estimate from the IMR posteriors.

\paragraph*{\textbf{Setup}.}
We analyse the TDI~2.0 channels $I\in\{A,E\}$, sampled at $\Delta t = 1\,$s over a window of $N=2^{14}$ samples that starts at $t_0 = 20\,M_f$ after the peak. 

Every method follows a \emph{fixed-point} architecture, so we use the IMR estimate values to produce the waveform with the model $\mathcal{M}_{13}$. We then make all acceptance decisions at that point using a greedy algorithm: 
\begin{itemize}
    \item \textbf{Greedy algorithm}: 
It starts from $S=\{(2,2,0)\}$ and, at each step, adds the eligible candidate with the largest score $\delta_{k|S}$, provided $\delta_{k|S} > \delta_{\rm th}$, so that $S \rightarrow S \cup \{k\}$. The scores are recomputed after each addition, and the algorithm stops when no remaining candidate exceeds the threshold. A candidate is eligible only once its prerequisites are in $S$: an overtone $(\ell,m,n{>}0)$ requires its fundamental $(\ell,m,0)$, and a quadratic mode requires its linear parents. Ergo $(2,2,1)$ requires $(2,2,0)$, and $((2,2,0) \times (3,3,0))$ requires $(2,2,0)$ and $(3,3,0)$ to be present. Candidates whose prerequisites are missing are skipped, and the next-ranked eligible mode is considered.
\end{itemize}

For the selection of possible modes in the chosen system, we use three different methods. The response of LISA is introduced differently for each method, see App.~\ref{app:notch_filter} for details.


\paragraph*{\textbf{$\mathcal{F}$-statistic}.}

For a mode set $S$ at fixed $(M_f,a_f)$, each mode enters through two templates with unit amplitude and phases $\phi = 0, \pi/2$, each passed through the response. Denoting by $\{g_\alpha\}$ these $2|S|$ quadrature templates, $x_\alpha = \langle d|g_\alpha \rangle$ and
$M_{\alpha\beta} = \langle g_\alpha | g_\beta \rangle$, maximising the likelihood analytically over the amplitudes gives~\cite{Cutler:2005hc}
\begin{equation}
  2F_S = \mathbf{x}^{\mathsf T} \mathbf{M}^{-1} \mathbf{x},
  \qquad \hat{\mathbf{a}} = \mathbf{M}^{-1}\mathbf{x}.
  \label{eq:fstat}
\end{equation}
The score for adding mode $k$ is
\begin{equation}
    \delta_{k|S} = 2F_{S\cup k} - 2F_S.
    \label{eq:fstat_score}
\end{equation}

\paragraph*{\textbf{Gram-Schur}.}
It is based on the SNR of the modes, but on top of the individual SNR, it considers the overlap of the modes. In practice, it works by computing the squared SNR ($\rho_{ij}^2$) of all modes and their cross terms to build the Gram matrix, where $i,j$ are two sets of the $(\ell, m, n)$ modes. Then,

\begin{equation}
  G_{ij} = \langle h_i \,|\, h_j \rangle ,
  \label{eq:gram}
\end{equation}
whose diagonal is each individual mode ${\rm SNR}^2$ and whose off-diagonal terms are the mode--mode correlations. The information that mode $k = (\ell, m, n)$ carries beyond a set $S$ is the Schur complement of $G_{SS}$ in $G_{S\cup k,\,S\cup k}$
\begin{equation}
  \tilde\rho^2_{k} = G_{kk} - G_{kS}\, G_{SS}^{-1}\, G_{Sk}
  = \big\| h_k - P_S h_k \big\|^2 ,
  \label{eq:schur_score}
\end{equation}
where $P_S$ is the noise-weighted projector onto $\{h_k\}_{k\in S}$,
\begin{align}
    P_S\, x & = \sum_{i,j\in S} h_i \,\big(G_{SS}^{-1}\big)_{ij}\, \langle h_j \,|\, x \rangle.
\end{align}

The partial ${\rm SNR}^2$ ($\tilde\rho^2_{k}$) is the part of the mode's power that no linear combination of the other modes in $S$ can reproduce. If small, the mode is either too quiet or degenerate with modes already in the model. The greedy Gram score is $\tilde\rho^2_{k|S}$ with a growing $S$. It uses the amplitudes computed with the IMR values and contains no noise, so it is a \emph{pre-processing} injection-only reference, not a criterion that can be applied to real data. It is evaluated with the analytic covariance, since an estimated covariance can make $G$ lose positive semi-definiteness. 

\paragraph*{\textbf{Notch filter}.} 
This method was proposed in~\cite{Ma:2022wpv} and later applied to real data in~\cite{Ma:2023cwe, Ma:2023vvr, Lu:2025vol}. We refer the reader to those studies for further information. The idea is to filter out a given QNM frequency with a filter specifically designed to surgically remove that one exact tone. By removing all the tones believed to be present, there should remain no excess of power. The root-sum-square (RSS) is a measure of ``how much power is left over after removing the modelled tones''---if the value is high, it means modes are being neglected.

Each mode $k$ is removed by a factor $\mathcal{F}_{k}(\omega; M_f, a_f)$ with a zero at $\omega_{k}$ (and its mirror), which cancels the mode whatever its amplitude and phase. Applied in the greedy sequence, the method removes the modes in $S$ from the data with a cascade of rational notch filters and measures the remaining power.
The filter for the set $S$ is then
\begin{align}
    \mathcal{F}_{k}(\omega; M_f, a_f)  & =
  \frac{\omega - \omega_{k}}{\omega - \omega^{*}_{k}}\,
  \frac{\omega + \omega^{*}_{k}}{\omega + \omega_{k}} ,\\
    \mathcal{F}_S &= \prod_{k\in S}\mathcal{F}_{k}.
  \label{eq:qnm_filter}
\end{align}
The statistic is then
\begin{equation}
   \ln\mathcal{L}_S(M_f, a_f) = -\frac{1}{2}\sum_{I\in\{A,E\}} \big(d_I^{\mathcal{F}_S}\big)^{\mathsf T}
  \big(C^{S}\big)^{-1} d_I^{\mathcal{F}_S},
  \label{eq:rss}
\end{equation}
where $d$ is the TDI data, and
\begin{equation}
   d_I^{\mathcal{F}_S} = d_I \cdot \mathcal{F}_{S}(\omega; M_f, a_f),
  \label{eq:filtered}
\end{equation}
Note that the filtered log-likelihood generalises the RSS residual of the filtered waveform used in Eq.~(30) of Ref.~\cite{Ma:2022wpv} to noisy data, by weighting the residual with the inverse noise covariance, similar to Ref.~\cite{Lu:2025mwp}.
Then, the final score is 
\begin{equation}
    \delta_{k|S}  = 2\big(\ln\mathcal{L}_{S\cup k} - \ln\mathcal{L}_S\big).
    \label{eq:rss_score}
\end{equation}

\subsubsection*{Criteria}

In order to select the modes we need to have a threshold that allows us to quantify whether a mode is indeed present. The most natural method is to assume a $\chi^2$ distribution when no signal is present, then use its $99th$ confident value as the threshold. In the case of the $\mathcal{F}$-statistic and (to some extent) the Gram-Schur method this assumption is true, however it no longer holds for the Notch filter, where the filter affects the power of the noise by the specific $\omega_k$. Therefore, an individual threshold has to be computed for each pair of $(S,k)$, and for several noise realisations. In Table~\ref{tab:thresholds} we show the used thresholds, and refer statistics-minded readers to App.~\ref{app:selection_thr} for the details. Nevertheless, there are some essential features to adjust in the Notch filter method to make it work correctly in our setup. Namely,
\begin{itemize}
  \item \emph{Filter-matched noise covariance.} Each filtered residual $d^{\mathcal{F}_S}$ is whitened with the covariance $C^{S}$ of noise passed through the same filter $\mathcal{F}_S$, rather than with the covariance of the unfiltered noise. Whitening $\mathcal{F}_S n$ with the covariance $C$ of the unfiltered noise leaves a noise contribution to ${\rm ln\, \mathcal{L}}_S$ whose expectation differs from $N$ per channel and varies with $\omega_k$.
  \item \emph{Future padding.} The pole term of $\mathcal{F}_{k}$ is evaluated by a backward recursion, which requires data beyond the end of the segment. Data and noise realisations are therefore filtered over a segment extended by $N$ samples and then trimmed to the original $N$.
  \item \emph{Per-candidate threshold.} The noise contribution to $\delta_{k|S}$ has a mode-dependent offset. Each candidate is therefore compared with its own threshold, the $99th$ percentile of $\delta_{k|S}$ on pure noise, which gives a 1\% false-alarm probability per test.
  \item \emph{Segment length.} The segment must span many cycles of the dominant mode: here we use $\simeq 192$ cycles of the $(2,2,0)$ mode. At $\simeq 18$ cycles the QNM-filter score retains only $\sim 14\%$ of the partial ${\rm SNR}^2$, whereas the $\mathcal{F}$-statistic is unaffected.
\end{itemize}

\begin{table}[hb]
\centering
\begin{ruledtabular}
\begin{tabular}{c c c}
Criterion & Score $\delta_{k|S}$ & Threshold \\ 
\hline
$\mathcal{F}$-statistic & $2F_{S\cup k} - 2F_S$
  & $9.21$ \\
Gram-Schur & $\rho^2_{k|S}$ (IMR amplitudes)
  & $9.21$ \\ 
Notch filter & $2\big(\ln\mathcal{L}_{S\cup k} - \ln\mathcal{L}_S\big)$
  & $\delta^{\rm th}_{k|S}$ \\ 
\end{tabular}
\end{ruledtabular}
\caption{Mode-acceptance scores and thresholds. Gram-Schur and $\mathcal{F}$-statistic use a single threshold for every test. The Notch filter threshold is calibrated separately for each candidate $k$ and conditioning set $S$ (App.~\ref{app:selection_thr}).}
\label{tab:thresholds}
\end{table}


\subsection{Mode inference}\label{sec:inference_intro}

Once the ranking of the expected modes is set, we can compare their prediction with a Bayesian analysis using two methods: \textbf{Fixed-modes Kerr} and \textbf{Reversible Jump} described below. Even though the latter does not need a ranking, it requires a finite set of candidate modes, since exploring an unbounded number of branches is prohibitive. We use the $13$ modes of $\mathcal{M}_{13}$ as candidates, and the $\mathcal{F}$-statistic results to guide the birth proposals.

As a template for the samplers we use the Kerr model where the value of the complex frequencies is solely determined by the remnant Kerr BH, see Eqs.~\eqref{eq:spheroidal}--\eqref{eq:h_spheroidal}. We sample over the Kerr values ($M_f, a_f$), the angles ($\iota, \psi$) and the amplitude and phase of each mode ($A_k, \phi_k$). Note that we neglect the initial phase ($\phi_0$) as it is degenerate with each mode's azimuthal phase. The priors are listed in Table~\ref{tab:priors}, where we use the IMR posteriors to inform a wider range for the angles and the Kerr values. This breaks some of the degeneracies between the parameters. Since the IMR posterior already contains the ringdown, part of the information is used twice, but the wide priors on $(M_f, a_f)$ keep this effect small for the remnant parameters.

\textbf{\textit{Fixed-modes Kerr} (FK.)} Sampling over all possible combinations of modes can take days or even weeks, so instead we use the QNM order estimated from the previous section and infer the parameters of $N \pm 2$ modes respecting the ranking, where $N$ is the optimal number of modes. The accepted modes come first, followed by the rejected ones ranked by their last score. Similarly to the greedy algorithm, we start from a set of modes $S$, compute its evidence, and add one mode at a time, $S \cup \{k\}$, comparing the Bayes factors between the different models $\mathcal{M}_N$, Eq.~\eqref{eq:B_factor}. Then, the models form a nested sequence following the greedy $\mathcal{F}$-statistic mode-selection ordering on the noisy data. 

For this analysis, we use \texttt{jax-ptemcee}~\cite{jaxptemcee, Vousden:2016eeu}, which is a parallel tempering ensemble sampler in \texttt{jax}, that allows for user-defined moves as well as differentiable moves such as the Fisher-Langevin or the differential evolution (DE) moves, which can help towards the end of the run.

The thermodynamic-integration estimator of the marginal likelihood on a discrete ladder  $\{\beta_i\}$ is
\begin{equation}
    \ln Z \approx \sum_{i} w_i  \langle \ln \mathcal{L} \rangle_{\beta_i},
    \label{eq:w_evidence}
\end{equation}
with $\beta = 1/T$. The weights follow from a trapezoidal rule in $\ln\beta$ on $[\beta_{\min}, 1]$ and in $\beta$ on
$[0, \beta_{\min}]$
\begin{equation}
    w_i = \tfrac12 \beta_i \left( \Delta_{i-1} + \Delta_i \right), \qquad \Delta_i \equiv \ln\frac{\beta_i}{\beta_{i+1}}.
\end{equation}
The uncertainty on $\ln Z$ combines two contributions. The first is the discretisation error, estimated from the difference between the full ladder and the ladder made of every other temperature. The second is the convergence error, which we derive as the difference between estimates from the first and second halves of the averaging window.

For model comparison,
\begin{equation}
    \ln B_{k:k-1} = \ln Z_k - \ln Z_{k-1}.
    \label{eq:B_factor}
\end{equation}
Then, one can use Jeffreys' scale for example, to evaluate the preference of one model over another. 

\textbf{\textit{Reversible jump} (RJ).}
Reversible-Jump Markov Chain Monte Carlo (RJMCMC) samplers are broadly used in GW analysis~\cite{Littenberg:2011zg, Cornish:2014kda, Karnesis:2023ras, Katz:2024oqg, Deng:2025wgk} when the number of signals in the data is unknown. Ringdown analyses present this kind of problem where one needs to estimate the parameters for each mode but also to identify which modes are present. It is therefore natural to use RJMCMC for our problem.

We use the reversible-jump, parallel-tempered ensemble sampler \texttt{Eryn}~\cite{Karnesis:2023ras}, and we set up some particular features according to our problem. The model has one always-active branch for the $(2,2,0)$ mode, with parameters $\{M_f, a_f, \cos\iota, \psi, \log A_{220}, \phi_{220}\}$, and twelve optional branches, one per remaining candidate mode. We chose this architecture so that higher modes can use the same spin and mass estimate as the fundamental one. Each branch then has two parameters $(\log A_{\ell mn}, \phi_{\ell mn})$ and either zero or one active leaf --this is analogous to saying that each QNM can be present once per template or not at all. The posterior therefore spans all $2^{12}$ mode sets compatible with the mode hierarchy mentioned in the greedy algorithm, Sec.~\ref{sec:mode_selection_intro}. The priors used for the sampling are listed in Table~\ref{tab:priors}. Parallel tempering over a fixed geometric ladder lets the hot chains visit low-amplitude and no-signal configurations and pass them to the cold chain, which is what allows modes to switch off.

\begin{table}[t]
\centering
\begin{ruledtabular}
\begin{tabular}{c c c c }
    Parameter & Prior & FK. & RJ \\
    \hline
    $M_f$ &   $\mathcal{U} $[0.8,1.2] $\times M_f^{IMR}$ & \ding{51} &  \ding{51} \\
    $a_f$ &  $\mathcal{U}$ [0.3 , 0.9] & \ding{51} &  \ding{51} \\
     cos $\iota$ & $\mathcal{N}$ (cos $\iota_{IMR}$, 0.01)  & \ding{51} &  \ding{51}\\
     $\psi$ & $\mathcal{N}$ ($\psi_{IMR}$, 0.01)  & \ding{51} &  \ding{51}\\
     log $A_{lmn}$ &  $\mathcal{U}[-23, -14 + 2n] - s_{lmn}$ & \ding{51} &  \ding{51} \\
     $\phi_{lmn}$ & $\mathcal{U}$ [0, 2 $\pi$]  & \ding{51} &  \ding{51}\\
\end{tabular}
\end{ruledtabular}
\caption{Priors of the parameters for each method. The amplitude bounds are referenced at the peak, raised by $2n$ for overtones, and shifted by $s_{lmn}$ to the start of the analysis window (Sec.~\ref{sec:results_inference}).}
\label{tab:priors}
\end{table}

\section{Results}\label{sec:results}

\subsection{Mode selection}\label{sec:results_selection}

\begin{figure}[ht]
    \centering
    \includegraphics[width=\linewidth]{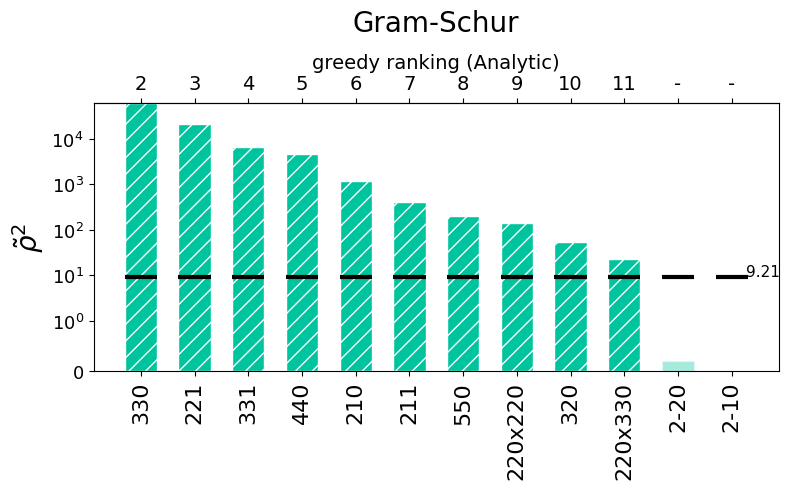}
    \includegraphics[width=\linewidth]{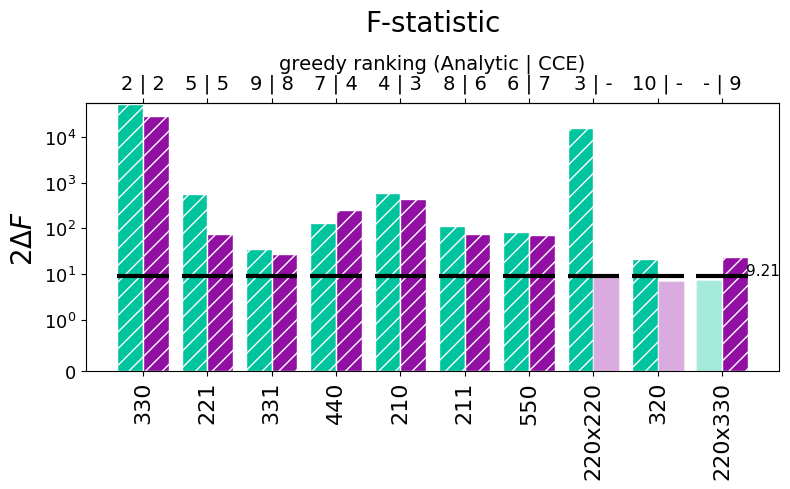}
    \includegraphics[width=\linewidth]{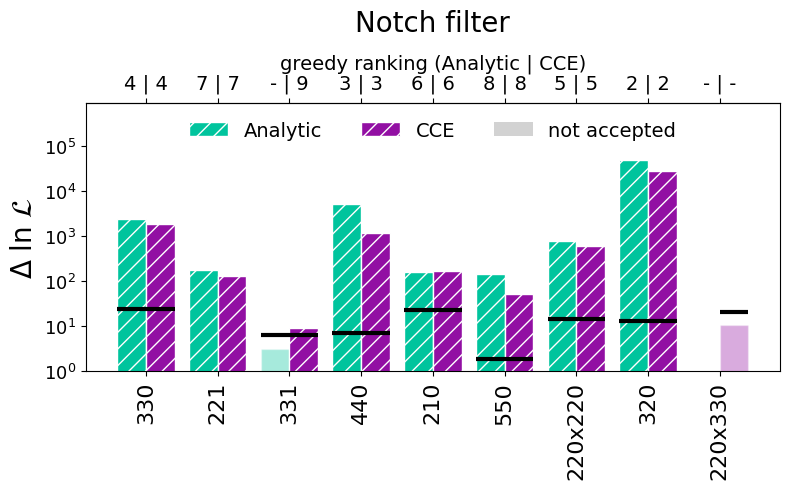}
    \caption{Scores of the different methods for the two analysed signals. The analytic model is plotted in green, while the CCE values are in purple. The threshold scores are marked with black lines, one single value for the Gram-Schur and $\mathcal{F}$-statistic, and a mode by mode value for the notch filter, Sec.~\ref{sec:mode_selection_intro} and App.~\ref{app:notch_filter}. }
    \label{fig:mode_selection}
\end{figure}

We present the results of each ranking method in Fig.~\ref{fig:mode_selection}. The modes accepted by the greedy algorithm are plotted in green for the analytic model and purple for the CCE injection. Their acceptance sequence is in the top x-axis, while the bottom x-axis indicates the mode. For consistency, we also show the first rejected mode (and where the algorithm stops) with shaded colour. The y-axis corresponds to the measure of each method. Namely, the $\mathcal{F}$-statistic uses the increase $2\Delta F = 2F_{S\cup k} - 2F_S$, Eq.~\eqref{eq:fstat_score}, the Gram-Schur method the partial SNR$^2$, Eq.~\eqref{eq:schur_score}, and the notch filter twice the difference in the log-likelihood, Eq.~\eqref{eq:rss_score}. In black we denote the threshold used for each method. Note that for the notch filter method, each mode has its own threshold as discussed before (App.~\ref{app:selection_thr}). 

In general, we see coherence in the selected modes across the different methods, despite differences in their ranking. The Gram-Schur method only works for analytic expressions, so it is added here in order to compare the analytic model results across the different methods. The $\mathcal{F}$-statistic method selects $9$ modes for the CCE waveform and $10$ for the analytic model. Between both methods for the analytic model case we can see that the ranking differs, but the modes that reach the threshold are similar, with the exception of the $(220\times330)$ dropped (by a small difference) by the $\mathcal{F}$-statistic. Additionally, the $\mathcal{F}$-statistic selects the quadratic $(220 \times 220)$ in $3^{rd}$ place, while the noiseless Gram-Schur selects it $9^{th}$. This discrepancy can be due to the noise realisation, however further tests should be done in order to confirm it, see Sec.~\ref{sec:results_inference}. Regarding the comparison between the analytic model and the CCE, the biggest difference is the inclusion of the quadratic $(220 \times 330)$ for CCE waveform, in place of the quadratic $(220 \times 220)$, as well as discarding the $(320)$. This discrepancy comes from fitting errors and mismodelling of the amplitudes, i.e. differences between the analytic model and the CCE waveform, rather than a method issue.

The notch-filter method gives the most similar selections for the two waveforms, differing only by the addition of $(331)$ for the CCE signal. This is not a sign of robustness, but of a lower sensitivity to the content of the weak modes. A notch at a given QNM frequency removes power not only from that mode but also from all modes still present in the residual that are close to its complex frequency, so the ranking is dominated by the strong modes and by the position of the candidate frequency relative to them. The clearest example is $(320)$. The Gram–Schur method, which ranks modes by their SNR, places it $10^{th}$, consistent with its low SNR. Similarly, the $\mathcal{F}$-statistic selects it in position number $10$ for the analytic model and discards it for the CCE signal. The notch filter, instead, selects it first, right after $(220)$. Because its frequency lies between that of $(220)$ and $(330)$, notching it removes power from the $(330)$ while absorbing residual power from the $(220)$. This was also observed in~\cite{Lu:2025mwp}. We assume this is indeed a method issue and more investigation to overcome this leakage is needed. Consequently, we will rely on the $\mathcal{F}$-statistic results for the following analysis.

\begin{figure*}[t]
    \centering
    \includegraphics[width=0.49\linewidth]{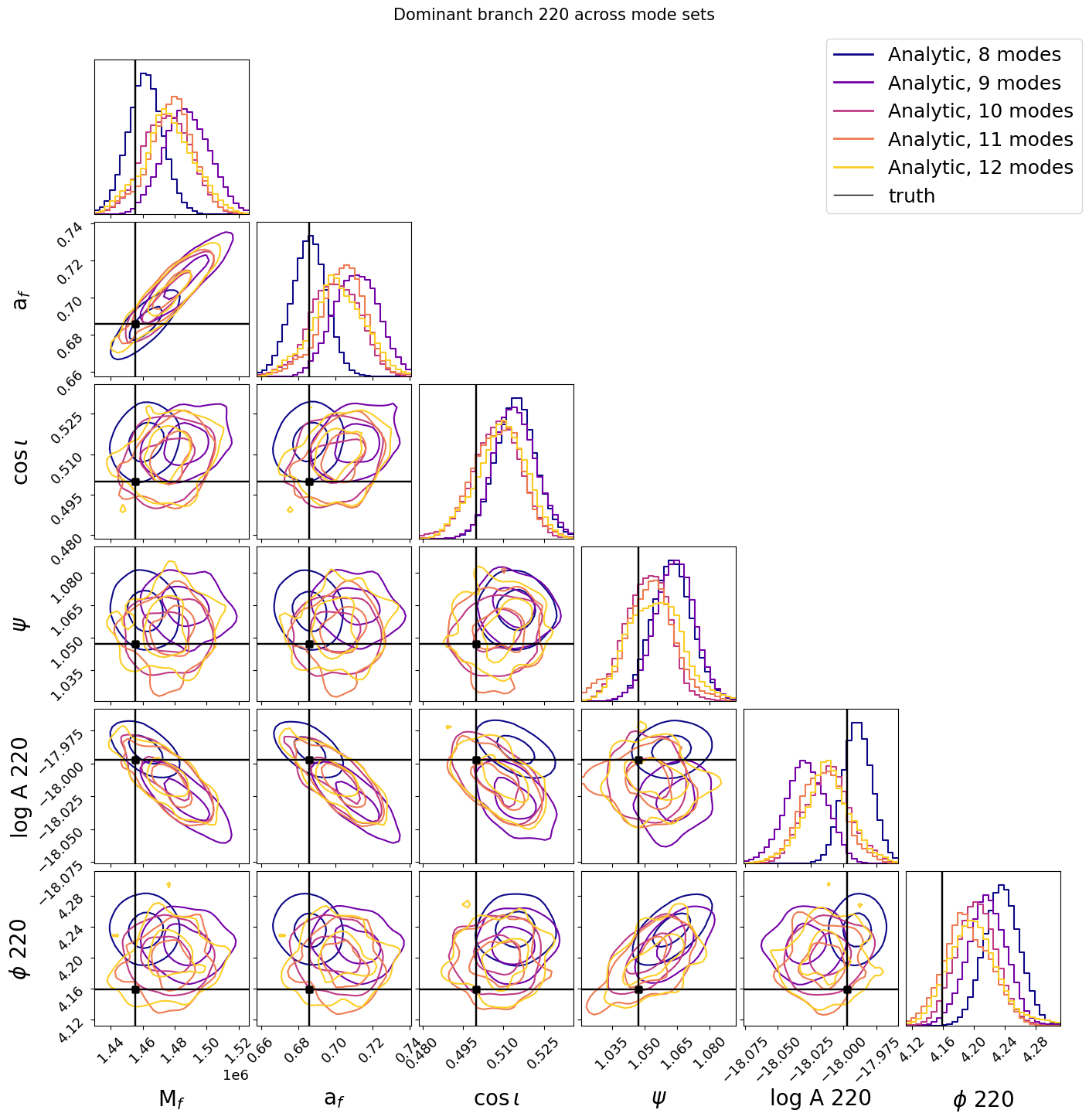}
    \includegraphics[width=0.49\linewidth]{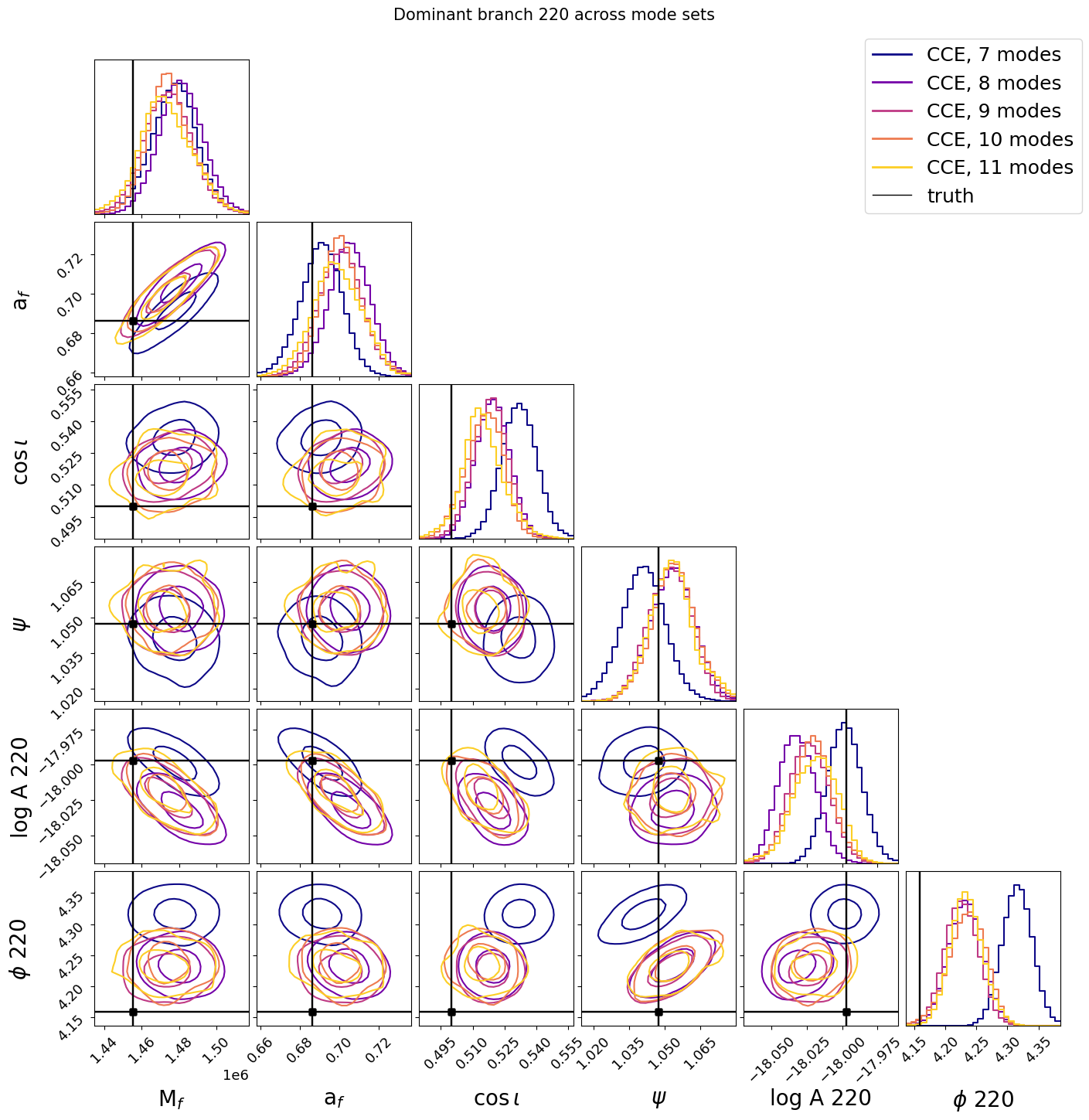}
    \caption{Posterior distributions for the different models. Left: estimation for modes $8-12$ for the analytic model. Right: estimation for modes $7-11$ for the CCE dataset.}
    \label{fig:FK_modes}
\end{figure*}

\subsection{Mode inference}\label{sec:results_inference}

The idea is to estimate the modes present in the data as well as their parameters through a Bayes factor comparison. With this in mind, we show the results of the different PE procedures.

Amplitudes and phases are defined at the start of the analysis window rather than at the peak. This removes most of the correlation between the amplitudes and $(M_f, a_f)$ along the degeneracy direction. The amplitude prior range is shifted accordingly by $\simeq 0.7$ ($n=0$), $1.4$ (quadratic) and $2.2$ ($n=1$), so that it spans the same physical amplitudes.

\textbf{\textit{Fixed-modes Kerr} (FK):}
We run \texttt{jax-ptemcee} with $2\,n_{\rm dim}+2$ walkers on a fixed temperature ladder, identical for all runs, that extends close enough to $\beta=0$ for the thermodynamic-integration evidence to be accurate to $\lesssim 0.01$.


Besides the stretch and differential-evolution moves, we add an amplitude-resolve move that steps along the $M_f$--$a_f$ degeneracy and redraws the amplitudes from their conditional distribution, which shortens the autocorrelation of $M_f$. All runs ($6000$--$8000$ production steps) reach $\hat{R} \simeq 1.01$, and $\ln Z$ drifts similarly in all runs, leaving the Bayes factors unaffected.

As discussed in the mode selection results (Sec.~\ref{sec:results_selection}), we use the prediction of the $\mathcal{F}$-statistic results in order to use $N \pm 2$ modes for Bayesian comparison, with $N$ the number of detected modes. Then, we run from $8$ to $12$ modes for the analytic model and from $7$ to $11$ modes for the CCE, where each time one mode from the $\mathcal{F}$-statistic ranking is added. 
We present the results in Fig.~\ref{fig:FK_modes} for the main parameters $\{M_f, a_f, \cos\iota, \psi, \log A_{220}, \phi_{220}\}$ and how they change as we increase the number of modes present in the recovery template. The left figure corresponds to the analytic model, while the right figure corresponds to the CCE injection. The order of the modes given by the mode selection pipeline is:

[$(220)$, $(330)$, $(220\times 220)$, $(210)$, $(221)$, $(550)$, $(440)$, $(211)$, $(331)$, $(320)$, $(220\times 330)$, $(2-20)$, $(2-10)$]

\noindent for the analytic model, while for the CCE the order is:

[$(220)$, $(330)$, $(210)$, $(440)$, $(221)$, $(211)$, $(550)$, $(331)$, $(220\times 330)$, $(320)$, $(2-20)$,  $(220\times 220)$, $(2-10)$].

\begin{figure}[t]
    \centering
    \includegraphics[width=\linewidth]{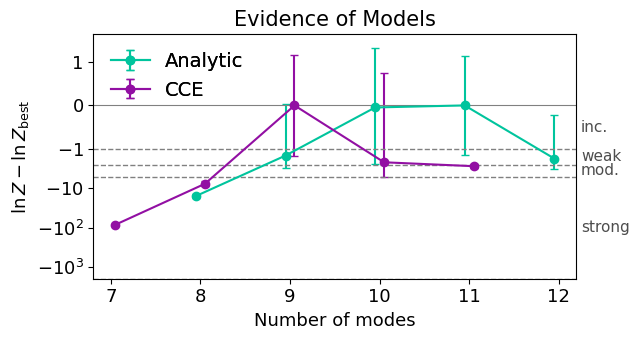}
    \caption{Logarithmic Bayes factor of the different models in green for the analytic model and in purple for the CCE signal. We add Jeffreys' scale in grey with ranges for inconclusive:$(-1, 0)$, weak:$(-2.5, -1)$, moderate: $(-5, -2.5)$, and strong: $(<-5)$. This results in $9^{+1}$ modes for the CCE and $11^{+1}_{-2}$ for the analytic model.}
    \label{fig:FK_evidence}
\end{figure}

\begin{figure}[t]
    \centering
    \includegraphics[width=0.5\textwidth]{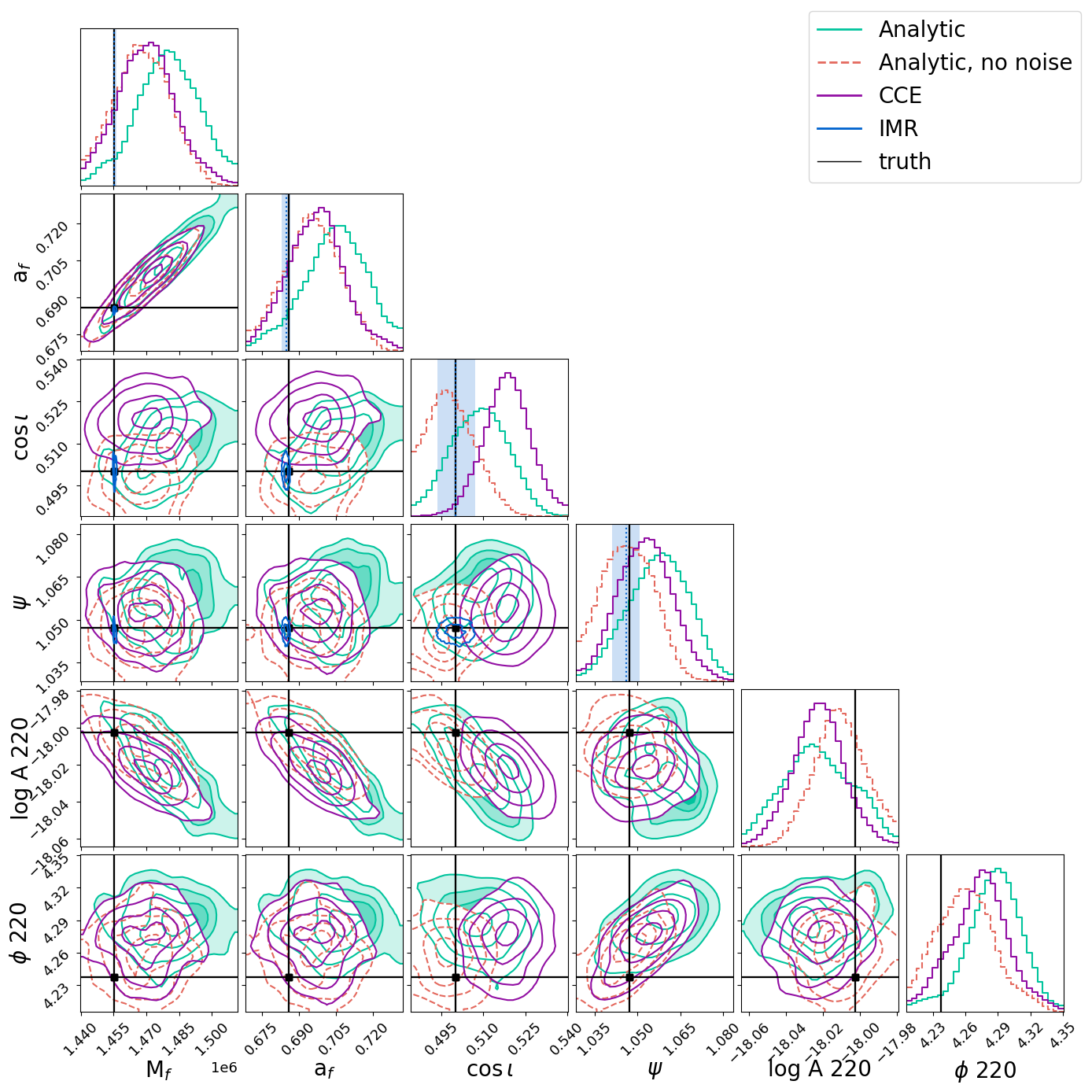}
    \caption{Posterior distribution of the first branch, containing the final mass, final spin, angles and the fundamental's amplitude and phase. We overplot the IMR estimates in blue, to show the posterior size.}
    \label{fig:nmodes_220}
\end{figure}

One important caveat to mention here is that there is a bias of about $2\sigma$ with respect to the injected value. A consistency check with a noiseless injection of the analytic model, performed with the \textbf{RJ} sampler (Fig.~\ref{fig:nmodes_220}), shows that about $1\sigma$ comes from the noise realisation and up to $\sim 0.6\sigma$ ($\sim 0.3\sigma$ for the CCE) from the amplitude prior. We discuss this effect in App.~\ref{app:log_prior}. We keep the log-uniform prior in the amplitude since the Bayes factors depend logarithmically on the prior range, whereas a prior flat in the amplitude quadratures would make them scale with the square of its arbitrary upper bound. It is, however, important to know about this shift and its origin in order to correct for it if needed, e.g. by reweighting (see App.~\ref{app:log_prior}). Since all models are analysed with the same prior, the model comparison remains fair, although the size of the shift grows with the number of weakly constrained modes. 

In both cases (analytic model and CCE), we can clearly see different posteriors for a low number of modes vs. the incorporation of higher harmonics which tend to converge to a similar mean value. This means that the weight in the $M_f-a_f$ posterior of modes $>11\, (9) $ is low, and mainly the modes $\leq 11 \, (9)$ are the ones necessary to correctly estimate the remnant parameters for the analytic model (CCE). Note however, that the CCE results tend to have less weight in shifting the posteriors as more modes are added. This could be explained by the fact that in CCE data the higher modes are either clearly resolved or consistent with zero, whereas in the analytic model data several of them are marginal.  

In order to claim the number of identified modes, we need to compare the Bayes factor, or $\ln \mathcal{B}$ between different models. We use Eq.~\eqref{eq:B_factor} to produce Fig.~\ref{fig:FK_evidence}, where we use Jeffreys' scale to denote the \{inconclusive:$(-1, 0)$, weak:$(-2.5, -1)$, moderate: $(-5, -2.5)$, strong: $(<-5)$\} thresholds with horizontal dashed lines.  Beyond $9$ modes in the analytic model, adding $(320)$ and $(220\times 330)$ leaves the evidence essentially unchanged ($\ln B \approx 0$ within the uncertainties). The data therefore neither favour nor disfavour these modes, consistent with their marginal $\mathcal{F}$-statistic scores in Sec.~\ref{sec:results_selection}. For the CCE data there is a clearer difference between supported and non-supported modes, and adding the non-supported modes does not shift the remnant posterior along the $M_f-a_f$ degeneracy.

In conclusion, similarly to the $\mathcal{F}$-statistic prognostic detectability, in the analytic model we can identify 10--11 modes albeit with weak support for the last two, while only 9 in the CCE waveform. So, the fast $\mathcal{F}$-statistic pipeline gives an accurate idea of the detection prospects. This is a useful result, since it avoids costly exploratory sampler runs by providing proposals for the modes present in the data.  


\begin{figure}[t]
    \centering
    \includegraphics[width=0.5\textwidth]{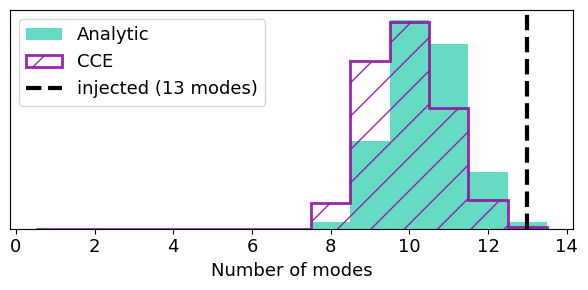}
    \caption{Posterior on the number of active modes from the \textbf{RJ} sampler (cold chain), for the analytic model (green) and the CCE waveform (purple). The dashed line marks the 13 modes of the analytic model $\mathcal{M}_{13}$. 
    }
    \label{fig:Nmodes_prob}
\end{figure}

\textbf{\textit{Reversible jump}:}

Each step of the $24$ walkers alternates in-model updates, grouped by angular family, with a reversible-jump birth or death of one optional mode, subject to the mode hierarchy. Births are proposed mostly around the $\mathcal{F}$-statistic estimates of each mode, and a remnant move as in \textbf{FK} reduces correlations between $(M_f, a_f)$ and the amplitudes.

After an adaptive warm-up, we record 2500 steps and use the last 2000 for the analysis.

\begin{figure}[t]
    \centering
    \includegraphics[width=0.5\textwidth]{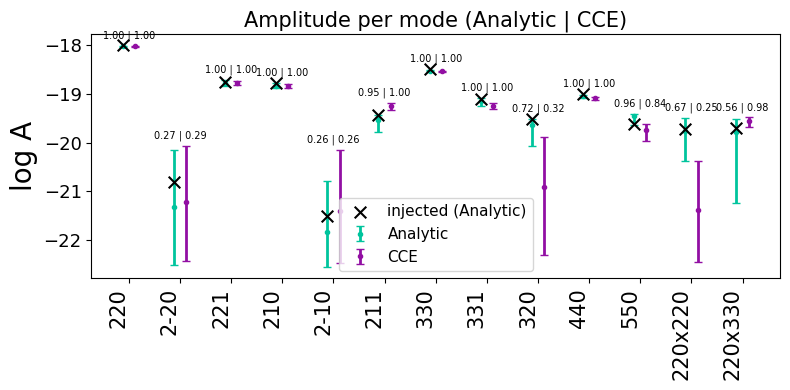}
    \caption{Activation probability $\mathcal{P}_{\rm a}$ (numbers) and recovered log-amplitude of each optional mode from the \textbf{RJ} sampler, for the analytic model (green) and the CCE waveform (purple).}
    \label{fig:Nmodes_logA}
\end{figure}

The results of the RJMCMC sampler are plotted in Figs.~\ref{fig:Nmodes_prob} and~\ref{fig:Nmodes_logA}. The first figure shows how many modes are present according to the statistics, while the second figure shows the probability of each mode to be within those selected modes, along with their estimated amplitude. Looking only at their activation probabilities (Fig.~\ref{fig:Nmodes_logA}) and using the standard $\sim 50 \%$ threshold to call a detection, we can detect 11 modes (all but the retrograde ones $(2-20), (2-10)$) in the analytic model, while 9 (all but $(2-20), (2-10), (320),(220 \times 220)$) are disentangled by the sampler for the CCE dataset.

A natural question for these model-selection samplers is whether a mode's activation probability reflects its amplitude. Naively, a mode with a small amplitude should be rarely active, since it barely contributes to the signal. This holds only for modes that the data constrain, whose $\mathcal{P}_{\rm a}$ approaches unity. For a mode the data do not constrain, $\mathcal{P}_{\rm a}$ is instead set by the prior range of its amplitude, a consequence of the Occam factor in Bayesian model comparison~\cite{MacKay_2003, Kass:1995loi}. Hence, the sampler can switch the mode on at amplitudes too small to affect the likelihood, at no cost, so $\mathcal{P}_{\rm a}$ measures the prior volume where the mode is invisible rather than its amplitude in the signal. To quantify this, suppose the data cannot distinguish the mode from noise below an amplitude
$A_{\rm det}$, while larger amplitudes are excluded. With $\mathcal{L}_0$ the likelihood without the mode, the evidence of the model with the mode is then 
\begin{align}    
    \mathcal{Z}_{\rm on} \simeq \mathcal{L}_0\,\Pi(A< A_{\rm det}) \equiv \mathcal{L}_0 r_\pi, \quad \text{while} \quad
    \mathcal{Z}_{\rm off}  = \mathcal{L}_0. 
    \label{eq:ev_on_off}
\end{align}

where we define the ratio of priors as

\begin{equation}
r_\pi = \frac{\log A_{\rm det}-\log A_{\min}}{\log A_{\max}-\log A_{\min}} 
\label{eq:p_definition}
\end{equation}
for a log-uniform amplitude prior on $[A_{\min}, A_{\max}]$, and we refer the reader to App.~\ref{app:pact} for further details on the derivation. In conclusion, a mode absent from the data with equal prior odds has approximately

\begin{equation}
  \mathcal{P}^{0}_{\rm a} = \frac{r_\pi}{1+r_\pi}.
  \label{eq:p_act}
\end{equation}

\begin{table}[t]
\centering
\begin{ruledtabular}
\begin{tabular}{l | ccc | ccc}
 & \multicolumn{3}{c}{analytic model} & \multicolumn{3}{c}{CCE} \\
\hline

Mode & $\mathcal{P}^{0}_{\rm a}$ & $\mathcal{P}_{\rm a}$ & Supported
     & $\mathcal{P}^{0}_{\rm a}$ & $\mathcal{P}_{\rm a}$ & Supported \\
\hline
$(221)$  & 0.24 & 1.00 & \ding{51} & 0.24 & 1.00 & \ding{51} \\
$(210)$  & 0.41 & 1.00 & \ding{51} & 0.41 & 1.00 & \ding{51} \\
$(330)$  & 0.56 & 1.00 & \ding{51} & 0.56 & 1.00 & \ding{51} \\
$(331)$  & 0.22 & 1.00 & \ding{51} & 0.22 & 1.00 & \ding{51} \\
$(440)$  & 0.24 & 1.00 & \ding{51} & 0.24 & 1.00 & \ding{51} \\
$(550)$  & 0.21 & 0.96 & \ding{51} & 0.21 & 0.84 & \ding{51} \\
$(211)$  & 0.22 & 0.95 & \ding{51} & 0.22 & 1.00 & \ding{51} \\
$(320)$  & 0.25 & 0.72 & \ding{51} & 0.25 & 0.32 & \ding{55}  \\
$(220\!\times\!220)$    & 0.25 & 0.68 & \ding{51} & 0.25 & 0.25 & \ding{55}  \\
$(220\!\times\!330)$    & 0.25 & 0.56 & \ding{51} & 0.25 & 0.98 & \ding{51} \\
$(2-20)$ & 0.25 & 0.27 & \ding{55}  & 0.25 & 0.29 & \ding{55}  \\
$(2-10)$ & 0.25 & 0.26 & \ding{55}  & 0.25 & 0.26 & \ding{55}  \\
\end{tabular}
\end{ruledtabular}
\caption{Posterior probability that each optional mode is active, $\mathcal{P}_{\rm a}$ (cold chain), compared with the value expected when the data carry no information about the mode, $\mathcal{P}^{0}_{\rm a}$ (Eq.~\eqref{eq:p_act}, with $A_{\rm det}=\sigma_A$). The $(220)$ mode is always active.}
\label{tab:pact}
\end{table}

In practice, we take $A_{\rm det}$ as the uncertainty of the mode amplitude, $\sigma_A $, evaluated at the estimated IMR parameters. Using the Fisher matrix, the uncertainty corresponds to the statistical error,
\begin{equation}
    \sigma_A^2 = \big( \Gamma_{A_k A_k}\big)^{-1}
    \label{eq:fisher}
\end{equation}
which accounts for the correlations with all other modes. This is analogous to setting the detectability threshold at an amplitude whose value is distinguishable from the noise, corresponding to $\rho\approx1$.

Table~\ref{tab:pact} compares $\mathcal{P}_{\rm a}$ from the cold chain with the computed $\mathcal{P}^{0}_{\rm a}$. Then, for the analytic model, only the retrograde modes are not supported, while for the CCE signal, the retrograde modes, $(320)$ and the quadratic $(220\times 220)$ are not supported. All other modes exceed $\mathcal{P}^{0}_{\rm a}$ substantially and are supported by the data. Note that $\mathcal{P}^{0}_{\rm a}$ is not evidence for or against the mode: it is set by the amplitude prior alone and acts as a mode-dependent threshold for considering the mode active. In this case both thresholds (the standard $50 \%$ and $\mathcal{P}^{0}_{\rm a}$) give the same list of modes, but if one wants to be consistent, one cannot set one single threshold for all modes when they have different weights in the signal and especially if there is a hierarchy filter involved\footnote{The hierarchy is introduced in the greedy algorithm description.}.

The posterior on the number of active modes (Fig.~\ref{fig:Nmodes_prob}) peaks at $N \simeq 10$--$11$ for the analytic model and $N \simeq 9$--$10$ for the CCE waveform, close to the number of modes supported by their activation probabilities, $11$ ($9$) (Table~\ref{tab:pact}). The two quantities answer different questions. The mean of the mode-count posterior equals the sum of the activation probabilities, $\langle N \rangle = \sum_k \mathcal{P}_{\rm a}(k)$. For a mode whose amplitude lies below the detection amplitude $A_{\rm det}$, switching it on leaves the likelihood unchanged, so it settles at the no-signal floor $\mathcal{P}^0_{\rm a} \simeq 0.25$ set by the prior. With three to five such modes, the floor adds roughly one mode to $\langle N \rangle$. To probe this, note that summing the activation probabilities gives $\sum_k \mathcal{P}_{\rm a} \simeq 10.4$ (analytic model) and $\simeq 9.9$ (CCE). The prior distribution over the mode set also influences this probability, since assigning equal weight to each allowed combination centres the prior mass at the mean value of $N$ (binomial-distribution), which the posterior follows whenever the data are uninformative.

\begin{figure}[t]
    \centering
    \includegraphics[width=\linewidth]{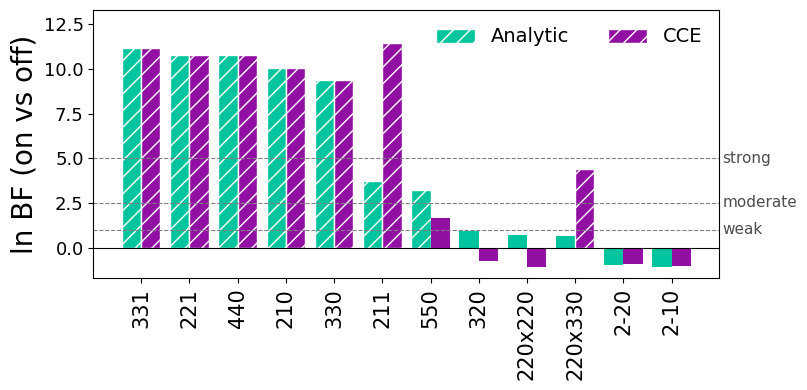}
    \caption{Bayes factor of the presence of different modes in the dataset. Green shows the results for the analytic model, while purple shows the CCE dataset.  We add Jeffreys' scale in grey with ranges for not supported: $(<0)$, inconclusive:$(0,1)$, weak:$(1, 2.5)$, moderate: $(2.5, 5)$, and strong: $(>5)$.}
    \label{fig:nmodes_bayes}
\end{figure}

The per-mode Bayes factor removes the prior odds, so modes at the floor have $\ln\mathcal{B} \simeq 0$. Counting the modes with at least moderate evidence ($\ln\mathcal{B} > 2.5$) together with the always-present $(220)$ gives $8$ modes for the analytic model and $8$ for the CCE waveform. This is shown in Fig.~\ref{fig:nmodes_bayes} in green for the analytic model and in purple for the CCE, with striped lines for the detected modes. Both values are smaller than in the mode-count posterior (Fig.~\ref{fig:Nmodes_prob}), where $N \simeq 10$--$11$ ($9$--$10$) for the analytic model (CCE). Note however that $(320)$, $(220\times220)$ and $(220\times330)$, are also weakly supported ($\ln\mathcal{B} \lesssim 2$) for the analytic model, and $(550)$ for the CCE. \textbf{FK} and \textbf{RJ} therefore agree on these weak modes, even though the support is not substantial. Whether one should account for the weak modes or not is still an open question, since the result will vary depending on the priors. The quantity to compare with the \textbf{FK} Bayes factors is therefore not the raw mode-count posterior, but the number of modes supported above their no-signal floor (Table~\ref{tab:pact}), $11$ ($9$) for the analytic model (CCE), which agrees with \textbf{FK}.

\begin{figure*}[h!]
    \centering
    \includegraphics[width=0.3\linewidth]{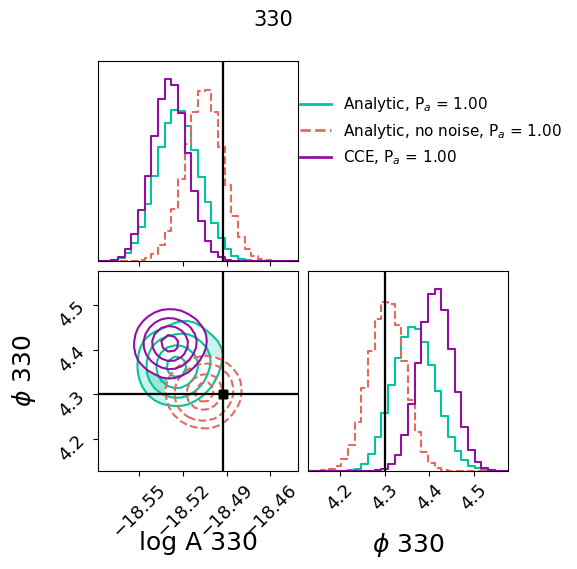}
    \includegraphics[width=0.3\linewidth]{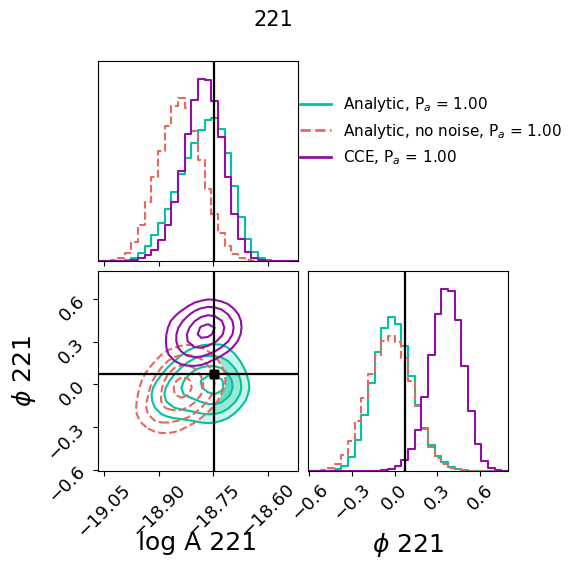}
    \includegraphics[width=0.3\linewidth]{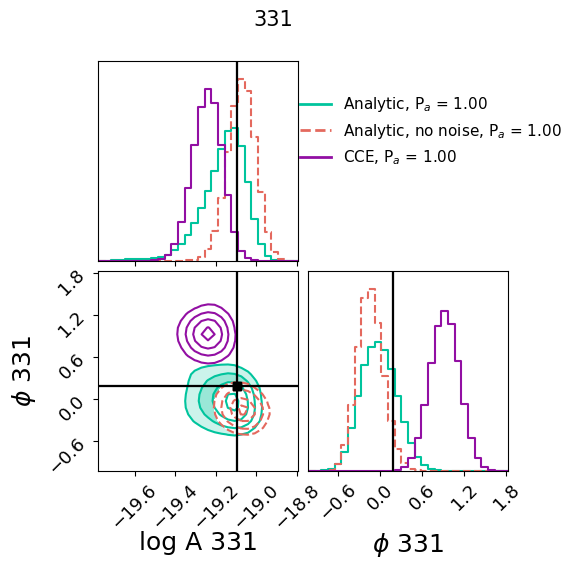}
    \includegraphics[width=0.3\linewidth]{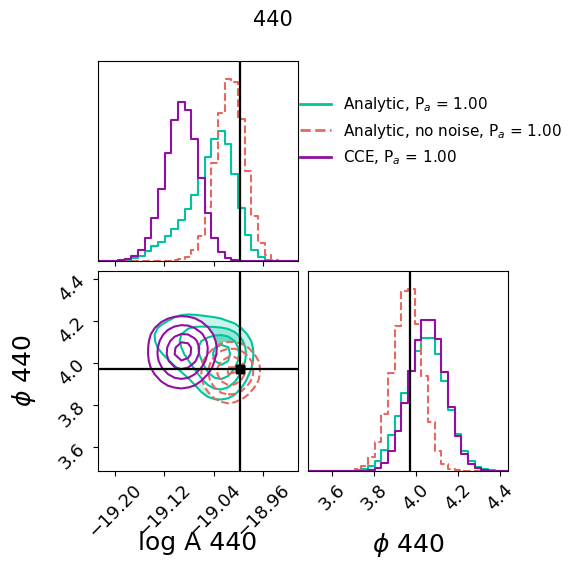}
    \includegraphics[width=0.3\linewidth]{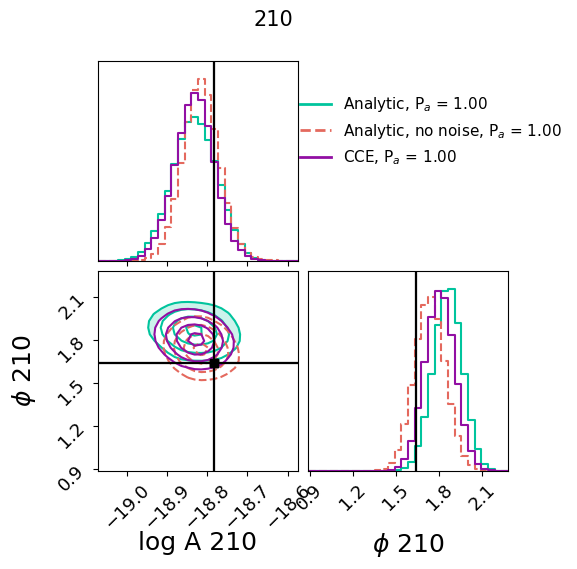}
    \includegraphics[width=0.3\linewidth]{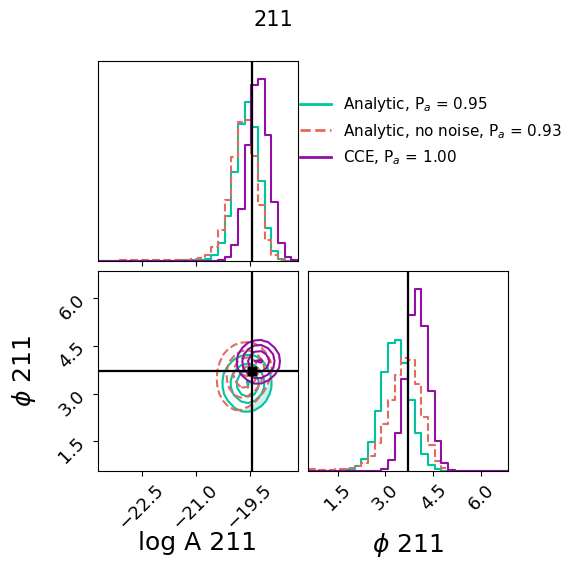}
    \includegraphics[width=0.3\linewidth]{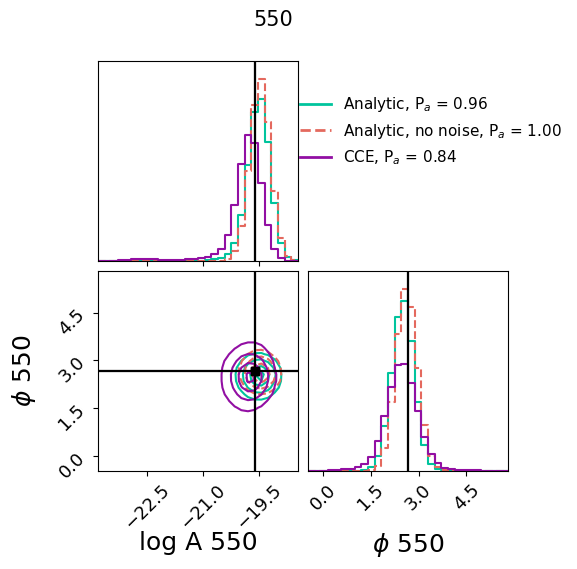}
    \includegraphics[width=0.3\linewidth]{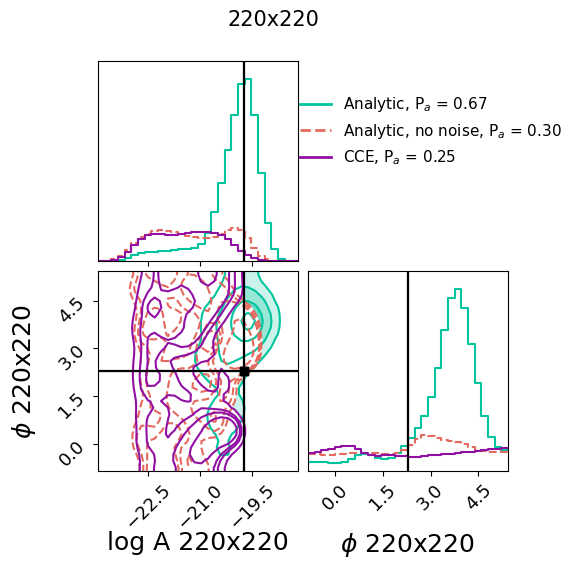}
    \includegraphics[width=0.3\linewidth]{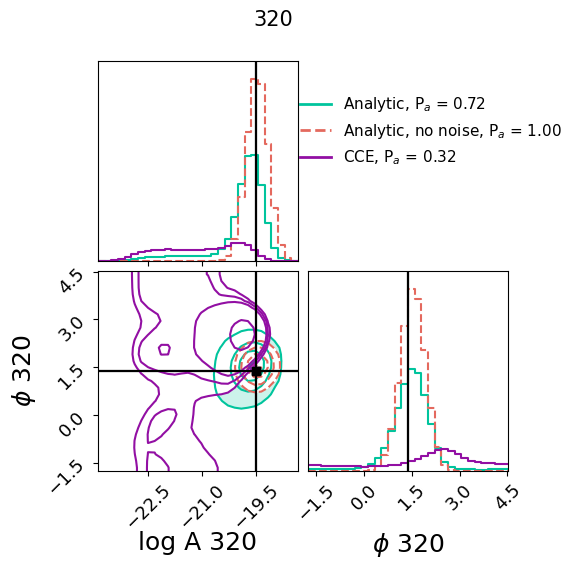}
    \includegraphics[width=0.3\linewidth]{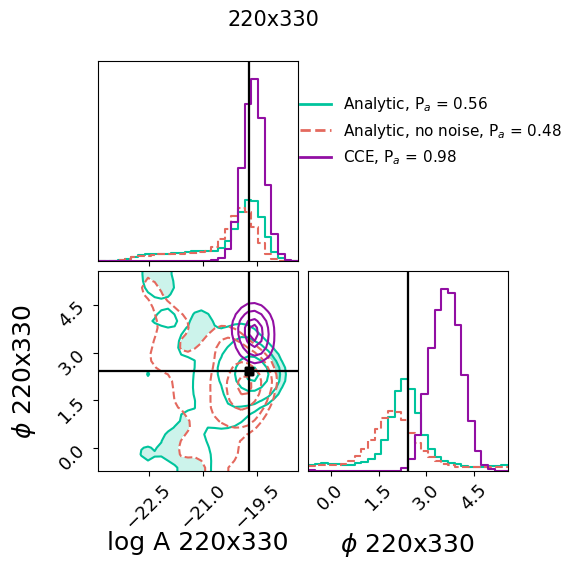}
    \includegraphics[width=0.3\linewidth]{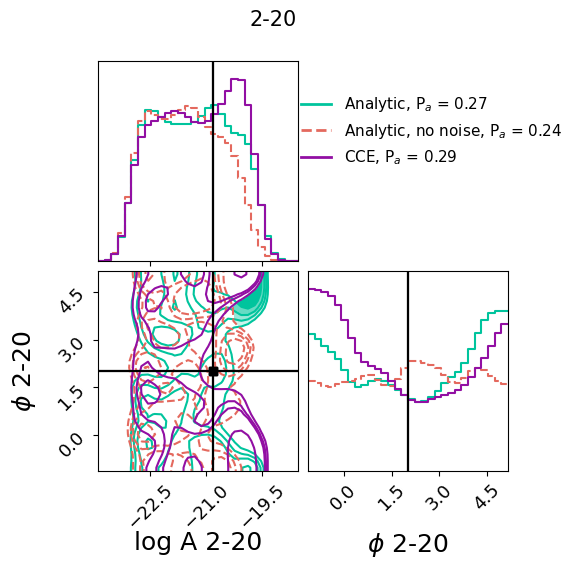}
    \includegraphics[width=0.3\linewidth]{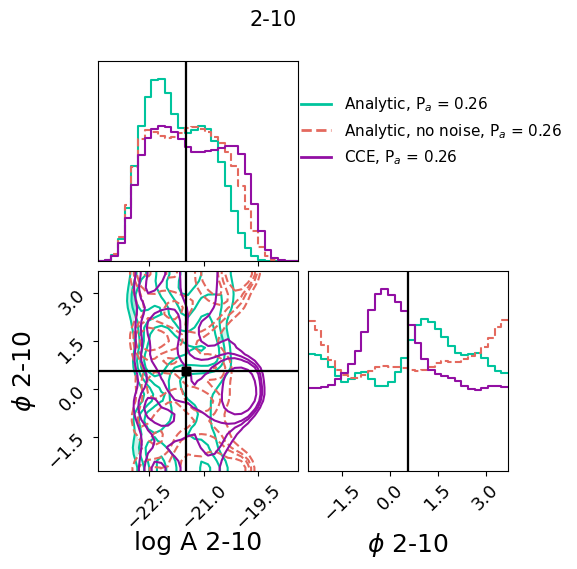}
    \caption{Posterior distribution of \textbf{RJ} on the amplitude and phase for each mode, ordered by their probability of being present.}
    \label{fig:Nmodes_corner}
\end{figure*}

We show in Fig.~\ref{fig:nmodes_220} the posteriors of the final mass and spin together with the angles, amplitude and phase of the fundamental mode $(220)$, ergo our first branch in the sampler. The CCE posteriors (purple) agree with the injected values within the $90\%$ credible interval, while for the analytic model (green) $M_f$ and $a_f$ lie at $\simeq 1.9\sigma$ and $\simeq 1.6\sigma$ from the truth. However, in the consistency check with a noiseless injection (dashed orange), we observe another offset of $\lesssim 0.6 \sigma$ for the analytic model ($\lesssim 0.3 \sigma$ for the CCE) in the mass-spin degeneracy introduced by the log-uniform amplitude prior\footnote{We introduced this issue in the \textbf{FK} results.} --we discuss this dependency in App.~\ref{app:log_prior}-- leaving the remaining $\lesssim 1 \sigma$ shift depending on the noise realisation. The posteriors from the IMR are marked with the $1\sigma$ error in blue colour.

For consistency we also show the corner plots of the other modes in Fig.~\ref{fig:Nmodes_corner}, where we observe that, when the probability of being active ($\mathcal{P}_{\rm a}$) is high the amplitudes and phases have Gaussian posteriors, while they present tails when the probability approaches the threshold ($\mathcal{P}^0_{\rm a}$). Considering that the analytic model acts as a guide for the CCE waveform we are confident in the results and assume that the observed shifts are not biases \textit{per se}, but modelling systematics. The CCE signal clearly identifies the quadratic $(220\times 330)$ while omitting modes $(220\times220), (320), (2-20), (2-10)$. As a check, we removed the $(5,5)$ harmonic from the CCE signal and found that neither $(220\times 330)$ nor $(550)$ is detected, confirming these results. Retrograde modes are ignored in the analytic model, while $(220\times220), (320)$ are enhanced. Note however that the quadratic $(220\times220)$ is dropped in the noiseless run, suggesting that the boost of that mode is related to the noise realisation, rather than a true detection. This was also discussed in Sec.~\ref{sec:results_selection}, where the $(220 \times 220)$ is selected in the $9^{th}$ position in the Gram-Schur results (noiseless), while it occupies the $3^{rd}$ position in the $\mathcal{F}$-statistic which was computed on the noisy dataset. Another noisy run was performed to check this discrepancy, resulting in a similar detection. This means that the noise enhances the detectability of that weak mode and, because of the degeneracy with the $(440)$ its amplitude is correctly estimated, whereas its phase is shifted.

Finally, combining all results we could say that the values in Table~\ref{tab:pact} summarise the detection of higher modes for both signals, with the caveat that some modes with weaker evidences are being included. Restricting the \textbf{RJ} samples to the selected mode set slightly shifts the remnant parameters ($\sim 0.4\sigma$), so the model-averaged posterior can be used for parameter estimation\footnote{The total shift comes from the noise and the prior, as explained in App.~\ref{app:log_prior}}. On the other hand, the posteriors of amplitude and phase for a given mode change considerably with the number of active branches, then if one were to perform a GR test with the amplitude ratios~\cite{Ma:2024qcv, Redondo-Yuste:2023seq}, extreme caution must be taken. As an example, let us imagine we want to compare the ratio of $(220 \times 220)$ with respect to $(220)$ in the controlled analytic model. First, we showed that the $(220\times220)$ detection is not robust, since its significance is driven by the noise realisation, and second, the amplitude of the quadratic mode varies with the activation of subdominant modes such as $(220 \times 330)$. Then, for these kinds of tests one should select a pair of modes where the amplitude--phase posteriors are unaffected by the activation of subdominant modes, and investigate whether the noise has some bias effect.

\section{Discussion and conclusions}\label{sec:conclusion}

We presented a prescription to estimate the number of modes in the ringdown. With just the estimated values from the IMR inference it is possible to rapidly constrain the number of expected modes. We show the results of three different methods with a preference for the $\mathcal{F}$-statistic method. The Gram-Schur method provides a noiseless reference, which, compared with the noisy $\mathcal{F}$-statistic, reveals the impact of the noise, assuming no mismodelling effects are present. The $\mathcal{F}$-statistic has a closed form with well-defined statistics that allow for its use on noisy datasets. Moreover, its results show very good agreement with the results from the MCMC runs.
The notch filter method has its caveats. The filter is all-pass for real frequencies, but a QNM sits at a complex frequency, so notching one mode also suppresses and phase-shifts neighbouring modes. In addition, a mode is removed exactly only at its true frequency, then a small error in the remnant mass or spin --the assumed IMR $(M_f, a_f)$ in our case-- leaves a residual of the dominant mode, which is partly absorbed by close modes. Both effects redistribute power among modes that are close in frequency, biasing their inferred power and hence their apparent presence (e.g. the leakage of $(220)$ into $(320)$).  

We performed two different MCMC analyses on each of the two noisy datasets (analytic model and CCE signals). The recovery waveform is the same Kerr template with free amplitude and phases. The first method \textbf{Fixed-modes Kerr}, needs the selection of the modes. Then, we estimated the parameters of 5 models ($\mathcal{M}_k$) for each dataset with $k=8-12$ ($7-11$) for the analytic model (CCE) data, with a ranking of modes given by the $\mathcal{F}$-statistic. Under a Bayesian comparison the estimated modes in the \textbf{FK} method are $11^{+1}_{-2}$ for the analytic model and $9^{+1}$ modes for the CCE. These numbers are consistent with the $\mathcal{F}$-statistic mode selection, which predicts 10 (9) modes for the analytic model (CCE).

The second method uses a \textbf{Reversible Jump} method, that analyses all possible combinations of modes, where no ranking is needed. In the \textbf{RJ}, we differentiate the results as interpreted by the mode-counting, the branch activation and the Bayes factor and their interplay. The mode count and the branch activation give similar numbers, with the caveat that modes with inconclusive or weak evidence are included, while the per-mode Bayes factor is the most conservative. Under this drawback, the results between \textbf{FK} and \textbf{RJ} agree, not only on the number but on the QNMs themselves. Using the Bayes factor per branch estimates fewer modes since the Occam factor penalises modes with low amplitudes.

These results show that multiple QNM identification is possible, either through a Bayes-factor comparison between mode counts or through the per-mode activation threshold from an RJMCMC, and that the two criteria select the same mode set. The modes below threshold have only a minor direct effect on the remnant parameters. Therefore, restricting the posterior to the detected mode set leaves the CCE posterior unchanged and moves the analytic-model $M_f$ by $\sim0.4\sigma$, since the likelihood is dominated by the well-measured modes. Weakly constrained modes can, however, affect $(M_f, a_f)$ indirectly through the shape of the amplitude prior. Along the $M_f$--$a_f$--$A_{220}$ degeneracy their best-fit amplitudes change, affecting the results \emph{indirectly}, since a log-uniform prior, which favours small amplitudes, tilts the posterior. Reweighting the samples to a prior flat in the amplitude quadratures moves the $M_f$ median about $\sim 0.6 \sigma$ ($\sim 0.3 \sigma$) towards the truth in both analytic-model runs (CCE run). This is an important result, since analyses that include weakly constrained modes, in particular spectroscopic tests that compare remnant estimates across mode sets, should therefore check the sensitivity of $(M_f, a_f)$ to the amplitude prior, which can be done cheaply by importance reweighting.

Finally, we note that the results of this study are based on a single system. The number of detectable modes will depend on the SNR, the remnant parameters, and the mode amplitudes. We expect that for systems with higher SNRs, more modes will be detectable, while for lower SNRs, fewer modes will be detectable. The remnant parameters will also affect the mode frequencies and damping times, which in turn will affect their detectability in the detector's frequency band. The mode amplitudes will also play a crucial role in determining which modes are detectable. The Fisher-matrix estimate of Ref.~\cite{Capuano:2025kkl}, which predicts that $N_{\min} \simeq 5$--$9$ modes (depending on the taper) are needed to avoid parameter biases for a source at our mass and redshift (for non-spinning progenitors with $q=0.5$), agrees with the $9$--$11$ modes identified here with a full Bayesian analysis. A systematic study of QNM detectability across a range of systems is left for future work, and will require amplitude fits that include more modes than those currently available.

\section*{Data availability}

The data that support the findings of this article are available from the author upon reasonable request.

\begin{acknowledgments}

We thank Kallol Dey and Enrico Barausse for insightful discussions on the analysis and for comments on the manuscript. We also thank Lorena Maga\~na-Zertuche and Nikos Karnesis for their help with the CCE waveforms and \texttt{Eryn}, respectively. We acknowledge the organizers of the ``Ringdown'' workshops: \textit{Ringdown Inside and Out} and \textit{Ringdown in Lisbon} for fostering a welcoming atmosphere and stimulating discussions that inspired this study. This work has been supported by the Agenzia Spaziale Italiana (ASI), Project n. 2024-36-HH.0, ``Attività per la fase B2/C della missione LISA''. 

During the preparation of this work the author used Claude (Anthropic, Claude Opus 5.5, via Claude Code) to optimise the code and the sampler's settings, and to correct and improve the text. All derivations, numerical results and statements were reviewed and verified by the author, who takes full responsibility for the content of the manuscript.
\end{acknowledgments}

\begin{appendix}
\appendix


\section{LISA response in mode selection}\label{app:notch_filter}

Ringdowns in LISA can last from seconds–minutes to hours, while its orbital geometry only changes on weekly-monthly timescales. This means that under the ``rigid constellation'' approximation, i.e. freezing the antenna pattern, arm lengths, and sky-position geometry at their values during the ringdown, every individual TDI link measurement, and the full combined channel, reduces to

\begin{equation}
    y(t) = Re \left[ \mathcal{T} (\alpha, \delta, \psi, t) \cdot h(t) \right]
\label{eq:frozen_response}
\end{equation}
Then, $\mathcal{F}_S$ (Eq.~\eqref{eq:qnm_filter}) removes the response-processed modes directly from the TDI channels, up to the accuracy of the constant-gain approximation. It requires no response model, sky position or amplitudes, as the only parameters are $(M_f, a_f)$ through $\omega_{k}$. 

Following Eq.~\eqref{eq:frozen_response}, in the TDI data, each QNM remains a damped sinusoid at the same complex frequency $\omega_k$ (together with its mirror $-\omega_k^{*}$, because the data are real). Only its amplitude and phase change due to the response, and they differ between channels. We verified this numerically against the full time-dependent response for our selected system. The constant-gain approximation holds to $\simeq 0.7\%$ RMS at TDI-channel level.

Equation~\eqref{eq:frozen_response} is why the response is included differently in the three criteria methods in the mode selection part (Sec.~\ref{sec:mode_selection_intro}). The $\mathcal{F}$-statistic and the Gram-Schur matrix build \emph{templates} that pass each mode through the full response at the source sky position using \texttt{lisax}. The notch filter criterion, instead, uses \emph{no response model at all}, as it acts directly on the TDI data, and removing a mode depends only on $\omega_k(M_f,a_f)$, whatever the gain  $\mathcal{T}(\alpha, \delta, \psi, t)$ is.

\section{Thresholds on the mode selection}
\label{app:selection_thr}

\emph{\textbf{$\mathcal{F}$-statistic threshold}.} When mode $k$ is absent from the data, adding it introduces two free linear parameters, so it follows a $\chi^2$ distribution with 2 d.o.f. ($\delta_{k|S}\sim\chi^2_2$). Thus, we use
\begin{equation}
  \delta_{\rm th}^{F} = \chi^2_{2}\big|_{0.99} = 9.21 .
\end{equation}
We use 99\% rather than 95\% because each greedy step tests $\sim 12$ candidates: at 95\% the per-test false-alarm rate leads to severe over-selection. We validated the null distribution with a non-QNM probe frequency $\tilde \omega_{\rm null} = 4\,\omega_{220} + i\,/\tau_{220}$, conditioned on all 13 modes (so no real mode leaks into the null), over 500 noise realisations. At $t_0 = 20\,M_f$, only $1.4\%$ of the null-probe $2\Delta F$ draws exceed $9.21$, consistent with the expected $1\%$.


\emph{\textbf{Gram-Schur threshold.}}
In the presence of a signal, $\delta_{k|S}$ from the previous method follows a non-central $\chi^2_2$ distribution with mean $2 +\lambda_{k|S}$, with a non-centrality 
\begin{equation}
  \lambda_{k|S} = \big\| h_k - \Pi_S h_k \big\|^2 ,
\end{equation}
where $\Pi_S$ projects onto both quadratures \{$g_\alpha$\} of every mode in $S$. This has the same form as the Gram partial ${\rm SNR}^2$ of Eq.~\eqref{eq:schur_score}, so both are noise-weighted signal powers in the same units. We therefore apply the same threshold $9.21$ to $\rho^2_{k|S}$, and a mode is accepted when the signal power uniquely exceeds the 99\% noise-only level. The Gram matrix uses a single fixed waveform per mode (IMR amplitude and phase), so $\rho^2_{k|S}$ is a deterministic, noiseless quantity with no null distribution of its own. Applying this criterion $\delta_{\rm th}=9.21$ is a convention, chosen so that the ideal reference and the $\mathcal{F}$-statistic are held to the same bar, rather than from a $\chi^2_2$ argument.


\emph{\textbf{Notch filter threshold.}} The notch is not an orthogonal projection, so $\delta_{k|S}$ has no closed-form null distribution. Each term of $\delta_{k|S}$ is whitened with its own estimated covariance, $C^{S\cup k}$, so the noise contributions to the two terms do not cancel exactly. The result is an offset that depends on the pair $(S,k)$. This offset ranges from $-1.3$ for $(550)$ to $-27$ for $(331)$, while the spread is similar for all candidates ($\sigma\simeq 4$--$6$). A shared threshold would therefore accept some signal-free modes far more often than the nominal 1\% and reject others that are present.

We instead calibrate a threshold for every comparison. Writing the data as $d=s+n$, and zeroing cross terms,
\begin{equation}
  \delta_{k|S}(d) = \delta_{k|S}(s) + \delta_{k|S}(n).
\end{equation}
If mode $k$ is absent from the data, $\delta_{k|S}(s)$ vanishes and the null distribution of $\delta_{k|S}$ is that of $\delta_{k|S}(n)$, which depends only on the noise, the filters and the covariances. We sample it with $N_n=100$ pure-noise realisations $n^{(j)}$ drawn from the SciRD PSD. Each is processed exactly like the data, which means, extended by $N$ future samples, filtered with $\mathcal{F}_S$ and $\mathcal{F}_{S\cup k}$, trimmed to $N$ samples, and whitened with $C^{S\cup k}$. The threshold is the 99th percentile,
\begin{equation}
  \delta^{\rm th}_{k|S} = q_{0.99}\Big\{\delta_{k|S}\big(n^{(j)}\big)\Big\}_{j=1}^{N_n},
\end{equation}
so that every individual test has a 1\% false-alarm probability, as for the $\mathcal{F}$-statistic. The same realisations are used for all pairs, so the thresholds of competing candidates are directly comparable. The calibration requires no knowledge of the signal, only of the noise model, and therefore applies to real data as well. Because the offset can be large and negative, $\delta^{\rm th}_{k|S}$ can be negative as well. A mode is then accepted if its score exceeds the level reached by noise alone, even when the score itself is below zero. At each greedy step, we add the eligible candidate with the largest margin $\delta_{k|S}-\delta^{\rm th}_{k|S}$, provided the margin is positive, and stop otherwise.


\section{Activation probability of an unconstrained mode}
\label{app:pact}

Consider one optional mode with log-amplitude $\log A$, uniformly distributed on $[\log A_{\min},\,\log A_{\max}]$, and phase $\phi$, uniform on $[0,2\pi)$. We denote all remaining parameters (remnant mass and spin, and the other modes' amplitudes and phases) by $\theta$, and compare the model
without the mode  $(\mathcal{M}_{\rm off})$, with likelihood $\mathcal{L}_{\rm off}(\theta)$, to the model with the mode $(\mathcal{M}_{\rm on})$, with likelihood $\mathcal{L}_{\rm on}(\theta,A,\phi)$.

By definition, their evidences are
\begin{align}
  \mathcal{Z}_{\rm off} &= \int \mathcal{L}_{\rm off}(\theta)\,\pi(\theta)\,d\theta , \\
  \mathcal{Z}_{\rm on}  &= \int \mathcal{L}_{\rm on}(\theta,A,\phi)\,\pi(\theta)\,\pi(A)\,\pi(\phi) \, d\theta\,dA\,d\phi .
\end{align}

Defining the likelihood ratio introduced by the mode as $R = \mathcal{L}_{\rm on}/\mathcal{L}_{\rm off}$, and assuming that $R$ depends only on the mode's own parameters, the Bayes factor becomes
\begin{equation}
    B \equiv \frac{Z_{\rm on}}{Z_{\rm off}}
    = \int R(A,\phi)\,\pi(A)\,\pi(\phi)\,dA\,d\phi.
    \label{eq:B_prior_average}
\end{equation}

Because $A$ is proportional to the SNR ($\rho\propto A$), if the data contain no contribution from the mode, adding it with amplitude $A$ changes the log-likelihood by $-\rho^2(A)/2$ on average. Then $R \simeq e^{-\rho^2(A)/2}$
Hence $R\simeq 1$ for amplitudes well below the noise and $R\simeq 0$ for detectable amplitudes, thus Eq.~\eqref{eq:B_prior_average} gives
\begin{equation}
  B \simeq \int_{A<A_{\rm det}} \pi(A)\,dA \equiv r_\pi ,
\end{equation}
which for the log-uniform prior is
\begin{equation}
  r_{\pi} = \frac{\log A_{\rm det}-\log A_{\min}}{\log A_{\max}-\log A_{\min}}.
\end{equation}
With equal prior odds for the mode being on or off,
\begin{equation}
  \frac{\mathcal{P}^0_{\rm a}}{1-\mathcal{P}^0_{\rm a}} = r_{\pi}
  \qquad\Longrightarrow\qquad
  \mathcal{P}^{0}_{\rm a} =\frac{r_{\pi}}{1+r_{\pi}} \le \frac12 .
  \label{eq:pact0}
\end{equation}
Therefore, if the data carry no information on the mode, it never appears more likely on than off, and its activation probability is fixed by the amplitude prior alone.

Nevertheless, this is valid under certain assumptions:
\begin{itemize}
    \item \emph{No degeneracy with other parameters.} In Eq.~\eqref{eq:B_prior_average} we assume amplitudes to be uncorrelated with other parameters. 
    \item \emph{Equal prior odds.} The mode hierarchy excludes some configurations and thus modifies the prior odds of the dependent modes.
    \item \emph{Mode absent from the data.} If the mode is present, $R\gg1$ near its true amplitude and $\mathcal{P}_{\rm a}$ exceeds $\mathcal{P}^0_{\rm a}$. This is the criterion used in Table~\ref{tab:pact}.
\end{itemize}
Eq.~\eqref{eq:B_prior_average} is exact under the first assumption while Eq.~\eqref{eq:pact0} is its approximation.


\section{Reweighting the prior}\label{app:log_prior}

In a Kerr ringdown the remnant mass and spin enter the signal only through the complex QNM frequencies. Because the dominant $(220)$ mode completes many cycles within the analysis window, its frequency is measured far more precisely than its damping time. Then, a nearly constant $\omega_{220}$ translates into a remnant posterior elongated along the mass-spin parameter space. Thus, an increase in $a_f$ is compensated by a proportional increase in $M_f$. When every mode carries a free amplitude and phase, and short-lived overtones are included, the residual changes in the damping times and in the subdominant frequencies along this curve are largely absorbed by small readjustments of the amplitudes and phases over a window starting at $t_0 = 20\,M_f$. The posterior in the $(M_f, a_f)$ plane is thus a narrow, curved elongated mode along Eq.~\eqref{eq:ridge}. With free angles, the maximum likelihood at the true remnant and at $M_f + 2\%$ differ by only $\Delta\ln\mathcal{L}\simeq0.2$, so the blob is a genuine degeneracy of the model, not a sampling artefact. The likelihood therefore varies slowly across the curve of constant $\omega_{220}$,
\begin{equation}
  \frac{\hat\omega_{220}(a_f)}{M_f} = \mathrm{const}.
  \label{eq:ridge}
\end{equation}

\begin{figure}[t]
    \centering
    \includegraphics[width=\linewidth]{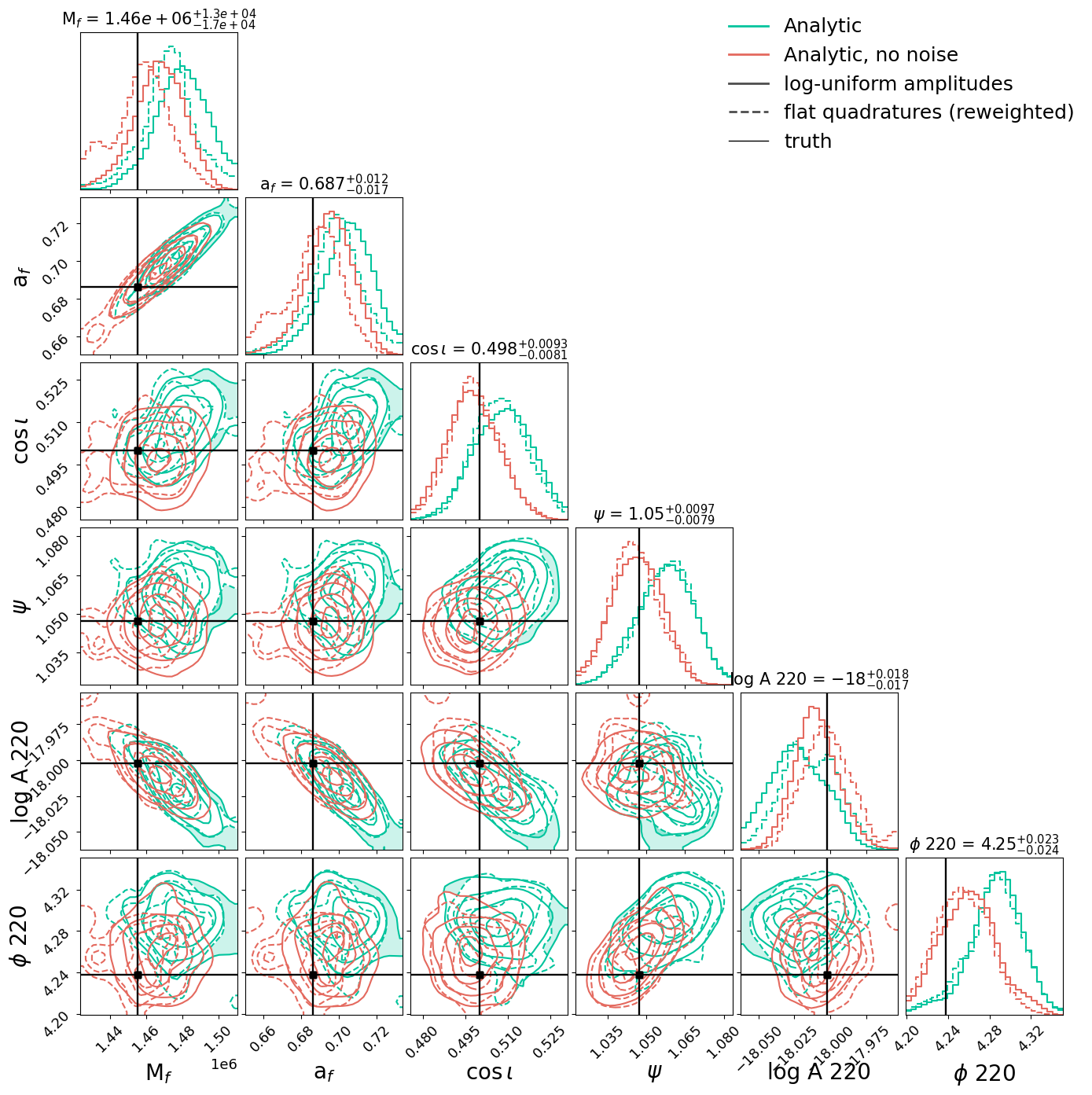}
    \caption{Posterior distribution of the noisy (noiseless) analytic model dataset plotted in green (orange). With dashed lines we show the reweighted posterior for flat quadratures instead of log-uniform prior in the amplitudes.}
    \label{fig:reweight}
\end{figure}

The origin is related to the log-uniform prior of the amplitudes. To see this, note that the remnant posterior is the joint posterior with all mode amplitudes marginalised, 
\begin{equation}
  p(\theta\,|\,d) \propto \pi(\theta)\int \mathcal{L}(\theta, \mathbf{x})\,\pi(\mathbf{x})\,d\mathbf{x}
\end{equation}
with $\theta = (M_f, a_f, \iota, \psi)$, and 
\begin{align}
    \mathbf{x}_k & = A_k e^{i\phi_k} \\
    & = (A_k\cos\phi_k,\, A_k\sin\phi_k)
\end{align}
At fixed $\theta$ the model is linear in $\mathbf{x}$. Each mode then contributes a factor equal to the prior mass under its likelihood peak, which sits at $\hat A_k(\theta)$ and has width $\sigma_k(\theta)$. The prior moves the remnant only if these factors change with $\theta$. A prior uniform in $\log_{10}A$ has density $\propto A^{-2}$ in the quadratures.

\begin{itemize}
  \item \emph{Strong modes} ($\hat A_k\gg\sigma_k$: $(220)$, $(330)$, $(210)$, $(440)$, $(221)$, $(331)$). The factor is $\propto(\sigma_k/\hat A_k)^2$, which changes by only a few per cent along the mode. Together these modes contribute $\lesssim0.2\sigma$.
  \item \emph{Weak modes} ($\hat A_k/\sigma_k\sim1$--$3$: $(220\times220)$, $(220\times330)$, $(320)$, $(211)$, $(550)$). Most of the log-uniform prior mass lies below the detection level, where the mode is effectively switched off. The likelihood of that ``mode off'' configuration depends on $\theta$. Along the blob, the remaining free amplitudes absorb the missing mode more easily. The prior therefore pulls the remnant towards the region where the weak modes are least needed.
\end{itemize}
A prior flat in the quadratures puts almost no mass near $A=0$, since the area element is $A\,dA\,d\phi$. It has no ``mode off'' contribution and leaves the remnant unchanged.

Since both posteriors share the likelihood, we can map the posterior under one prior onto the other by importance reweighting. In the sampled coordinates $(\log A_k, \phi_k)$, $dx\,dy = A\,dA\,d\phi = \ln 10\,A^2\,d\log A\,d\phi$, so for samples drawn under $\pi_1$ (uniform in $\log A$) the weights for $\pi_2$ (flat in the quadratures) are 
\begin{equation}
  w_i = \frac{\pi_2(\theta_i)}{\pi_1(\theta_i)} = \prod_k A_{k,i}^2 .
\end{equation}
The reliability of the reweighting is measured by the effective sample size ${\rm ESS} = (\sum_i w_i)^2/\sum_i w_i^2$. We show the reweighted main-branch corner plot in Fig.~\ref{fig:reweight}. From this figure it is clear that the bias we see in the samples comes mostly from the noise realisation, with a smaller contribution from the prior of the amplitudes. This shift applies to \textbf{RJ} as much as to \textbf{FK}. As long as we are aware of this feature, we can always correct it.

\end{appendix}

\bibliography{biblio}

\end{document}